\pdfoutput=1
\documentclass[aps,prl,twocolumn,superscriptaddress,showpacs,floatfix,longbibliography]{revtex4-2}
\usepackage{graphicx} 
\usepackage{amsmath,amssymb,amsfonts,float,graphics,epsfig,epstopdf,color,verbatim,tabularx,bm,multirow,appendix}
\usepackage{tikz}
\usetikzlibrary{arrows.meta,positioning}
\usepackage{wasysym}
\usepackage[utf8]{inputenc}
\usepackage[T1]{fontenc}
\usepackage{xcolor}
\usepackage{dsfont}
\usepackage{textcomp}

\usepackage{graphicx}%
\usepackage{xcolor}
\usepackage{dcolumn}
\usepackage{xspace}
\usepackage{time}
\usepackage{booktabs}
\usepackage{makecell}
\usepackage[normalem]{ulem} 

\usepackage{comment}

\definecolor{LinkColor}{rgb}{0.256,0.439,0.588}
\usepackage{hyperref}
\hypersetup{
colorlinks=true,
citecolor=LinkColor,
linkcolor=LinkColor,
urlcolor=LinkColor
}
\usepackage{cleveref}
\Crefname{equation}{Eq.}{Eqs.}
\Crefname{figure}{Fig.}{Figs.}

\newcommand{\newsect}[1]{\noindent \textit{\textcolor{blue}{#1.---}}}

\begin{document}
\title{Pseudo-localization of fractional quantum Hall liquids in ideal Chern bands}

\author{Hazel Feixue Chen}
\affiliation{Department of Physics and HK Institute of Quantum Science \& Technology, The University of Hong Kong, Pokfulam Road,  Hong Kong SAR, China}
\affiliation{State Key Laboratory of Optical Quantum Materials, The University of Hong Kong, Pokfulam Road,  Hong Kong SAR, China}

\author{Ting-Tung Wang}
\email{leowdd@connect.hku.hk}
\affiliation{Department of Physics and HK Institute of Quantum Science \& Technology, The University of Hong Kong, Pokfulam Road,  Hong Kong SAR, China}
\affiliation{State Key Laboratory of Optical Quantum Materials, The University of Hong Kong, Pokfulam Road,  Hong Kong SAR, China}
\affiliation{Department of Physics and Astronomy “Augusto Righi”, University of Bologna, via Irnerio 46, 40126 Bologna, Italy}

\author{Inti Sodemann Villadiego}
\email{sodemann@itp.uni-leipzig.de}
\affiliation{Institut f\"ur Theoretische Physik, Universit\"at Leipzig, 04103 Leipzig, Germany}

\author{Zi Yang Meng}
\email{zymeng@hku.hk}
\affiliation{Department of Physics and HK Institute of Quantum Science \& Technology, The University of Hong Kong, Pokfulam Road,  Hong Kong SAR, China}
\affiliation{State Key Laboratory of Optical Quantum Materials, The University of Hong Kong, Pokfulam Road,  Hong Kong SAR, China}

\begin{abstract}
The paradigmatic Laughlin wave functions of fractional quantum Hall liquids in ordinary Landau levels are known to behave as Coulomb plasmas with good screening properties, except at extremely small fillings. By performing a hybrid Monte Carlo study of Laughlin states in ideal Chern bands with magnetic fields created by a lattice of solenoids, we demonstrate that even the celebrated $\nu=1/3$ Laughlin state can undergo a transition into a dielectric where each electron localizes in a solenoid. Interestingly, we have found that before this complete localization occurs, the Laughlin state displays an intermediate regime of {\it pseudo-localization} where most electrons localize at solenoids while only a few remain unbound. This pseudo-localized regime is analogous to a bad plasma with poor screening, in contrast to the good-plasma behavior of Laughlin states in the lowest Landau level. As a consequence, the anyon quasiparticles of pseudo-localized Laughlin states are expected to become anomalously large compared to the conventional case of ordinary Landau levels. The relevance to moir\'e systems is discussed.
\end{abstract}

\maketitle

\newsect{Introduction}
The recent discovery of fractional quantum anomalous Hall (FQAH) states~\cite{Tang2011_flat_chern_band,Sun2011_flat_chern_band,Neupert2011_flat_chern_band,Sheng2011_FQAH_checkerboard_fermion,Regnault2011_FCI} in moir\'e twisted $\mathrm{MoTe}_2$ and rhombohedral graphene~\cite{Cai2023_signature_fqah_mote2, Park2023_observation_fqah_mote2, Zeng2023_thermo_evidence_fqah_mote2, Xu2023_Observation_FQAH_tMote2, Lu2024_FQAH_multilayer_graphene,park2025observation,luExtended2025}, has triggered a wave of efforts to understand these fascinating fractionalized states of matter in this new arena~\cite{liSpontaneous2021,devakulMagic2021,crepelAnomalous2023,reddyFractional2023,wangFractional2024,yuFractional2024,dongTheory2024,zhouFractional2024,dongAnomalous2024,juThe2024,Lu_FQAH_thermodynamic2024,lufractional2024,luContinuous2026,longChiral2026}. In these systems, FQAH states appear proximate to a remarkably rich variety of other states, including superconductors~\cite{xuSignatures2025,hanSignatures2025,choiSuperconductivity2025,shiDoping2025}, integer quantum anomalous Hall states~\cite{luExtended2025}, metals~\cite{Ji2024LocalProbe}, and charge-ordered or other insulating states~\cite{Butler2026FractionalGapless, Hadjri2026QuantumTransitions}. Therefore, understanding their stability and connections to other states~\cite{luInteraction2024,luContinuous2025,longSpectra2026} is among the most urgent problems  of correlated topological matter.

The FQAH states in some of these systems have been argued to arise in flat bands that can be approximated as {\it ideal Chern bands}~\cite{ledwithFractional2020,dongComposite2023,moralesMagic2024,shiAdiabatic2024,liVariational2025,tanParent2024,dongAnomalous2024,tanVariational2025}. In an ideal Chern band, single-particle wavefunctions can be written as $\psi({\bf r})=f(z)\Phi_0({\bf r})$, where $f(z)$ is any function of the holomorphic coordinate $z=x+iy$, and $\Phi_0({\bf r})$ with \(\mathbf{r}=(x,y)\) is a fixed function common to all single-particle states for a given band~\cite{Roy2014_band_geometry_fci,jacksonGeometric2015,claassenPosition2015,tarnopolskyOrigin2019,wangExact2021,ozawaRelations2021,meraKahler2021,ledwithVortexability2023,estienneIdeal2023}. Therefore, ideal Chern bands retain the essential holomorphicity of the Lowest Landau level that allows the explicit writing of Laughlin and other paradigmatic many-body wave-functions~\cite{laughlinAnomalous1983,haldaneFractional1983,trugmanExact1985,mooreNonabelions1991,ledwithFractional2020,wangExact2021,ledwithVortexability2023,liuTheory2025,canoIdeal2026}. Such ideal Chern bands, also referred to as Aharonov-Casher bands, can also be viewed as the zero Landau level of a  Dirac fermion in a spatially changing magnetic field $B({\bf r})=-(\hbar/2e)\nabla^2 \ln (\Phi_0^\dagger({\bf r})\Phi_0({\bf r}))$~\cite{aharonovGround1979,dubrovinGround1980,dongDirac2022,estienneIdeal2023,shiAdiabatic2024}. Explicit microscopic calculations in moir\'e materials often find that this effective magnetic field can be highly concentrated at certain points in the moir\'e unit cell, as if it were created by a periodic lattice of thin solenoids~\cite{wuTopological2019,yuGiant2020,ledwithFractional2020,moralesMagic2024,shiAdiabatic2024,liVariational2025,kolarRobustness2026}.

\begin{figure} [htp!]
    \centering
    \includegraphics[width=\columnwidth]{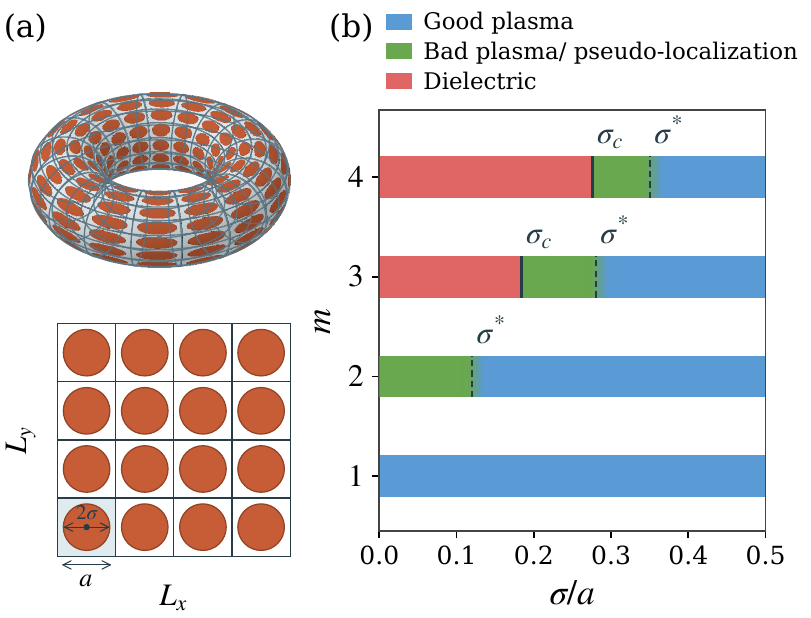}
    \caption{\textbf{Model and pseudo-localization regime.} (a) Square lattice of solenoids (bottom) on a periodic torus (top). The field is uniform inside disks of radius $\sigma$ and zero outside. Each disk carries $m$ flux quanta; $a=\sqrt{2\pi m}\,\ell_B$ gives one electron per cell at $\nu=1/m$. (b) HMC phase diagram: good plasma (blue), pseudo-localized bad plasma (green), and dielectric (red). The green regime combines dielectric-like local correlations with long-distance screening. Solid boundaries $\sigma_c$ are theory-guided BKT estimates; dashed boundaries $\sigma^*$ are specific-heat crossovers. For $m=2$, pseudo-localization occurs without a resolved finite-radius dielectric transition; $m=1$ remains a good plasma.}
    \label{fig:model}
\end{figure}

Inspired by these observations, we study Laughlin states in an ideal Chern band whose effective magnetic field is generated by a square lattice of solenoids with tunable radius $\sigma$ (Fig.~\ref{fig:model}). This model allows us to investigate how concentrating magnetic flux modifies the fundamental correlations and behaviors of Laughlin states. In a uniform magnetic field, the Laughlin wavefunction develops crystal-like order only at extremely small fillings, $\nu=1/m$ with $m\gtrsim70$~\cite{laughlinAnomalous1983,gannMonte1979,caillolA1982,herlandFreezing2013}. Recent plasma-mapping arguments~\cite{moitraInstability2026,devakulfreeze2025} and numerical studies~\cite{IyerHigher2026,luebbekePlasma2026} have shown that concentrating $m$ flux quanta within each solenoid can instead drive a Berezinskii--Kosterlitz--Thouless (BKT) transition even at $\nu=1/3$: below a critical radius $\sigma_c$, each electron localizes at a solenoid~\footnote{We choose $m$-fluxes per solenoid to have the simplest commensuration of one electron per solenoid on average. Notice that this differs crucially from the standard moir\'e setting in which each unit cell has one flux per unit cell.}. Under the plasma analogy, this is a plasma--dielectric transition driven by electron binding to the spatially nonuniform neutralizing background, without spontaneous symmetry breaking~\cite{clerouin2Dclassical1987,choquardInonization1989,AlastueyComment1988,berezinskiiDestruction1971,berezinskiiDestruction1972,kosterlitzOrdering1973,kosterlitzThe1974,minnhagenThe1987}.

\begin{figure*} [htp!]    
\centering    
\includegraphics[width=\textwidth]{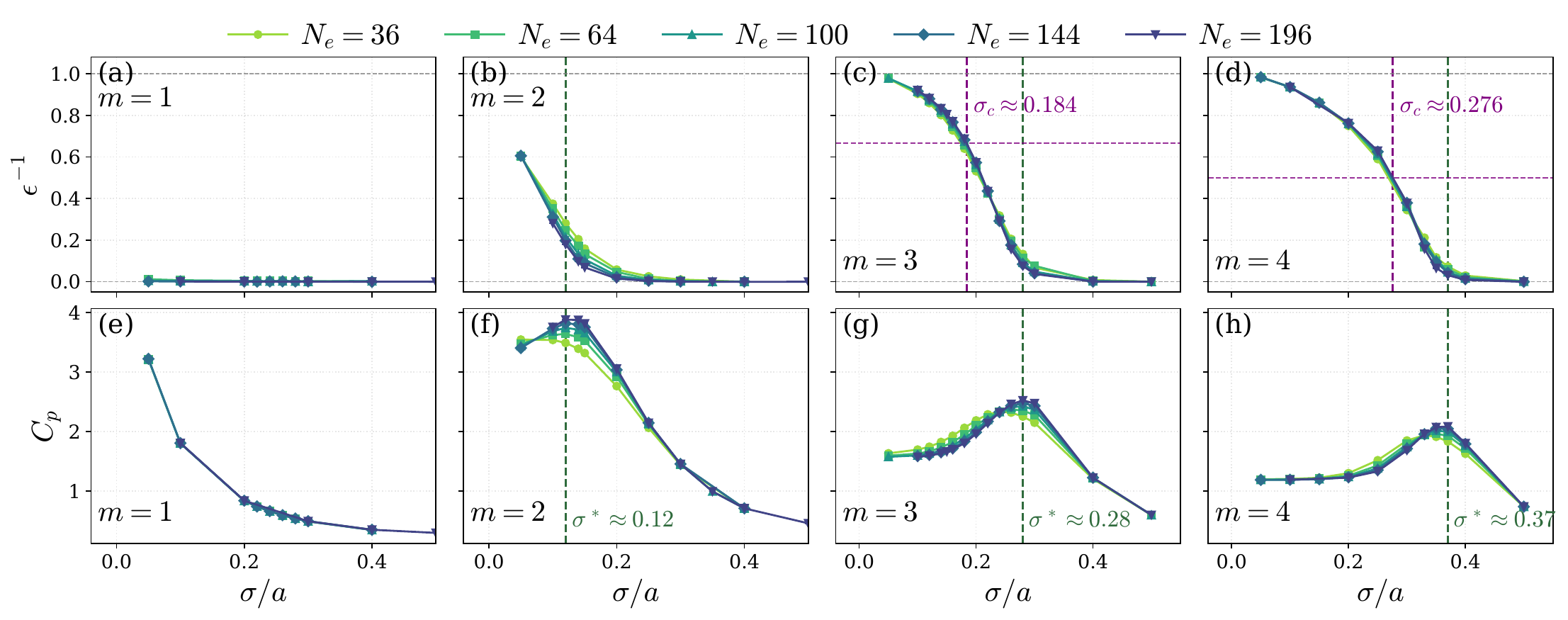}    
\caption{\textbf{Pseudo-localization crossover and estimated BKT boundary.} \textbf{(a)--(d)} Long-wavelength $\epsilon^{-1}$ versus $\sigma/a$ for $m=1,2,3,4$; colors and markers distinguish $N_e=36$--$196$. Purple horizontal lines mark the theoretical BKT value $2/m$~\cite{moitraInstability2026}; purple vertical lines mark its crossings with the $N_e=196$ data, used to estimate $\sigma_c$. \textbf{(e)--(h)} Classical-plasma specific heat $C_p$. Green vertical lines mark its maxima, defining the crossover $\sigma^*$. For $m=3,4$, $\sigma^*>\sigma_c$ separates pseudo-localization from the estimated dielectric boundary. These scales set the dashed and solid boundaries in Fig.~\ref{fig:model}(b), respectively.}    
\label{fig:eps_C}
\end{figure*}

 In this study, we will provide further numerical evidence for the existence of such plasma-dielectric transition of Laughlin wave-functions, but also uncover an intricate behavior of correlations and quasi-particle shapes and sizes as the transition is approached. In particular, we have found an intermediate regime of {\it pseudo-localization} that develops while the Laughlin state still maps to a plasma with  perfect screening at asymptotically long-distances. In this regime most electrons bind to the solenoids, while a dilute population remains delocalized and sustains screening over much larger distances. The state therefore behaves as a bad plasma, exhibiting dielectric-like correlations at short distances while retaining perfect screening at long distances. Consequently, fractionally charged anyon excitations are expected to extend over distances much larger than the typical inter-electron separation, even at $\nu=1/3$. We identify the onset of pseudo-localization through a pronounced peak in the classical-plasma specific heat, marking a crossover within the plasma regime (Fig.~\ref{fig:eps_C}). At $\nu=1/3$, this crossover precedes the estimated BKT transition at $\sigma_c$. Related behavior occurs in two-component Coulomb gases~\cite{deutschEquilibrium1974,hansenTwo1985,samajThermodynamic2000,kalinayThermodynamic2002}, two-dimensional XY models~\cite{tobochnikMonte1979,vanhimbergenHelicity1981,guptaCritical1992,nguyen2021superfluid}. A maximum in the specific heat of the frustrated magnet \(\mathrm{TmMgGaO_4}\) ~\cite{huEvidence2020} also occurs above its proposed upper BKT transition ~\cite{liKosterlitzThouless2020}. 
 

To investigate this separation of screening scales, we extend the hybrid Monte Carlo (HMC) framework of Refs.~\cite{wang2026hybrid,wangMany2026} to Laughlin states on the torus~\cite{haldane1985periodic,wangLattice2019}. In this approach, Hamiltonian-guided trajectories propose collective updates of all electron coordinates, reducing the random-walk behavior of conventional local Metropolis sampling. This approach enables simulations of larger systems, providing access to the long-distance screening response needed to characterize the pseudo-localized regime.

\begin{figure*}[htp!]
\centering
\includegraphics[width=\textwidth]{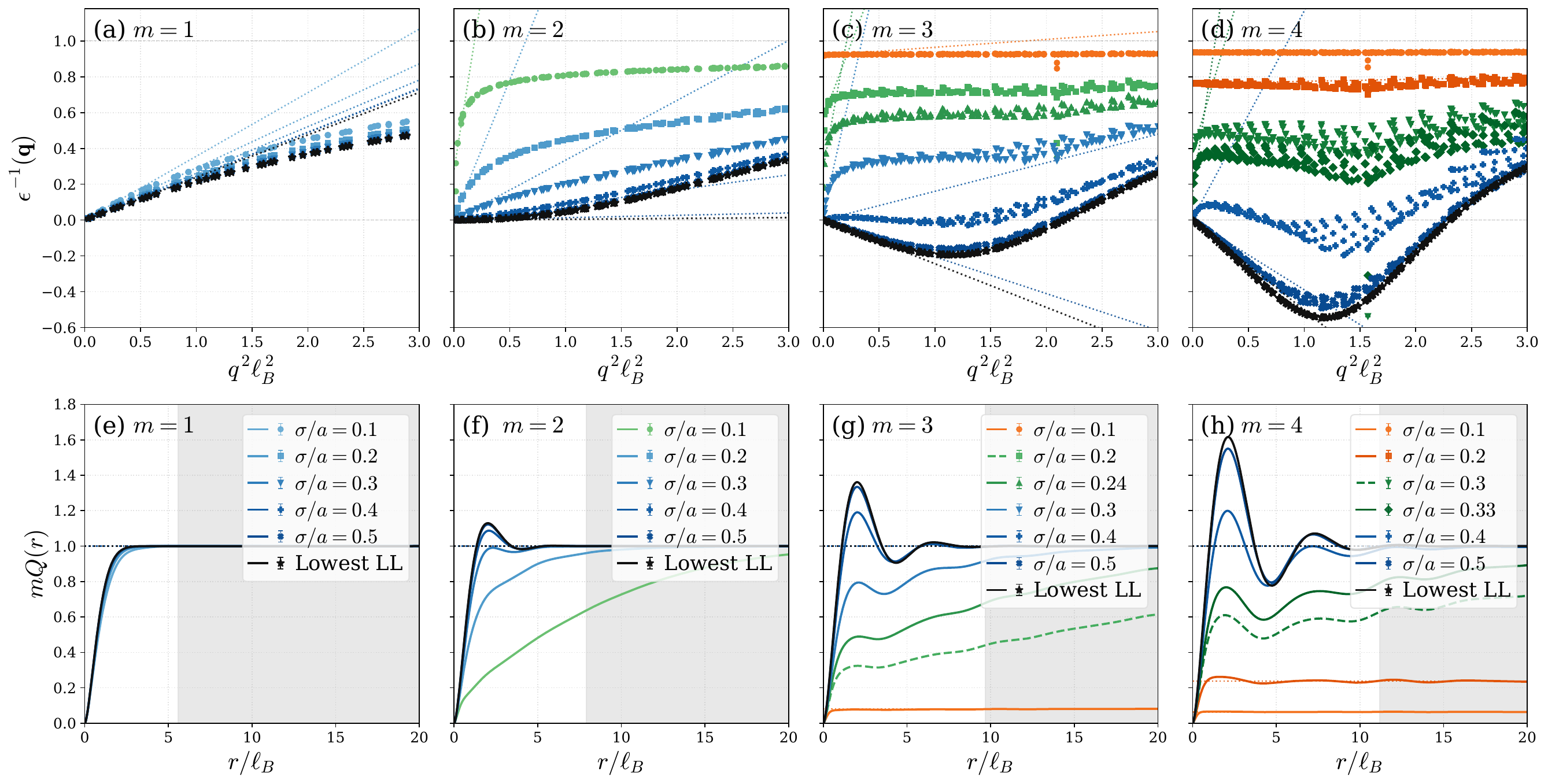}
\caption{\textbf{Screening across the pseudo-localized regime.}
\textbf{(a)--(d)} Inverse dielectric response versus $q^2$ for $N_e=196$ and $m=1,2,3,4$. Marker shapes denote $\sigma/a$; blue, green, and red denote good plasma, bad plasma, and dielectric regimes. Black markers are uniform-field references. Dotted small-$q$ fits estimate $\epsilon^{-1}(0)$. The green curves cross from a dielectric-like plateau to screening at smaller $q$.
\textbf{(e)--(h)} Accumulated screening charge $Q(r)$ for the same parameters. Black curves are uniform-field references; dotted levels follow from the inferred $q\to0$ response. Shaded distances $r>L/(2\pi)$ use phase-dependent extrapolation, rather than directly resolved torus data (SM~\cite{seesup}).}
\label{fig:eps_q}
\end{figure*}

\newsect{Model and Method}
We consider the generalized Laughlin state at $\nu=1/m$ in a square torus with $L_x=L_y=L$~\cite{haldane1985periodic,ledwithFractional2020,wangExact2021,canoIdeal2026}, which is given by:



\begin{equation}
\label{eq:wavefunction_torus}
\Psi(\{z_i\})
=
\prod_{v=1}^{m}
f(Z-Z_v)
\prod_{i<j}^{N_e}
[f(z_i-z_j)]^m
\exp\left[
-\sum_{i=1}^{N_e}\phi(\mathbf r_i)
\right],
\end{equation}
where $z_i=x_i+iy_i$, $\mathbf r_i=(x_i,y_i)$, $Z=\sum_i z_i$, and $f(z)=\vartheta_1(\pi z/L|i)$~\cite{haldane1985periodic}. The zeros $Z_v$ specify the center-of-mass sector. The effective field obeys $\nabla^2\phi=eB/\hbar$ and is uniform inside solenoids of radius $\sigma$, vanishing outside. Their centers $\mathbf X_k$ form a square lattice with $a=\sqrt{2\pi m}\,\ell_B$ and $m$ flux quanta per solenoid, giving one electron per cell [Fig.~\ref{fig:model}(a)]. Thus $N_\phi=mN_e$ and $L^2=2\pi mN_e\ell_B^2$, with $\ell_B^2=\hbar/(e\bar B)$ for average field $\bar B$. We set $e=\ell_B=\hbar=1$. The corresponding form-factor potential is~\cite{moitraInstability2026}
\begin{equation}
\phi(\mathbf r)=\frac{y^2}{2\ell_B^2}
+m\sum_k\chi_\sigma^{\mathrm{tor}}(\mathbf r-\mathbf X_k).
\label{eq:magnetic potential}
\end{equation}
Here, $\chi_\sigma^{\mathrm{tor}}(z)=g(z)+u_\sigma(z)$, with $g(z)=\ln|\vartheta_1(\pi z/L|i)|-\pi[\operatorname{Im}(z)]^2/L^2$ the periodic counterpart of $\ln|z|$. The correction $u_\sigma(z)=-\ln(|z|/\sigma)+(|z|^2-\sigma^2)/(2\sigma^2)$ inside $|z|<\sigma$, and zero outside, spreads each point flux over a disk. Details of the sampling of $|\Psi|^2$ using HMC~\cite{wang2026hybrid,wangMany2026} are given in the Sec.~\ref{sec:SM_HMC} of the Supplemental Material (SM)~\cite{seesup}.


\newsect{Density correlations and screening}
The probability density $|\Psi|^2$ in Eq.~\eqref{eq:wavefunction_torus} maps to a classical one-component Coulomb plasma at inverse temperature $\beta=2m$ \footnote{In units where the electrons have plasma-mapping charge $q_e=-1$.}, with neutralizing background $\rho_b(\mathbf r)=eB(\mathbf r)/(mh)$ and inverse dielectric function averaged over one unit cell given by~\cite{moitraInstability2026}:
\begin{equation}
\epsilon^{-1}(\mathbf{q})
=1-\frac{2mS(\mathbf q)}{|\mathbf q|^2}
\end{equation}
\noindent where $S(\mathbf q)=\bigl[\langle|\sum_{j=1}^{N_e}e^{i\mathbf q\cdot\mathbf r_j}|^2\rangle-|\langle\sum_{j=1}^{N_e}e^{i\mathbf q\cdot\mathbf r_j}\rangle|^2\bigr]/N_\phi$ is the connected structure factor and $\mathbf q=(2\pi/L)(n_x,n_y)$ with integers $n_x,n_y$. The limit $\epsilon^{-1}=\lim_{\mathbf q\to0}\epsilon^{-1}(\mathbf q)$ vanishes in a plasma and is finite in a dielectric, and is expected to jump to zero from its universal value of $2/m$ at a BKT transition separating these states~\cite{moitraInstability2026,choquardInonization1989,AlastueyComment1988}. 

Figures~\ref{fig:eps_q}(a)--(d) show our numerical calculation of $\epsilon^{-1}(\mathbf{q})$ for the $m=1,2,3,4$ Laughlin states for different values of solenoid radii $\sigma$. For the integer quantum Hall state, i.e. $m=1$ in Fig.~\ref{fig:eps_q}(a), we have found that $\epsilon^{-1}(\mathbf{q})$  displays very little variation even when the solenoids become very small,  while consistently displaying the perfect screening behavior of a plasma $\epsilon^{-1}=0$. This is in striking contrast with the behavior we have found for the strongly correlated Laughlin states, i.e., $m=2,3,4$ in Figs.~\ref{fig:eps_q}(b)-(d), which display markedly different regimes of behavior as the solenoid radii change. At larger solenoid radii (dark blue curves) we find that $\epsilon^{-1}(\mathbf{q})$ is nearly identical to that of the standard Laughlin state in an ordinary Landau level (black curve) with a deep minimum of wave-vector comparable to the interparticle distance and associated with the celebrated minimum of the magneto-roton dispersion of the Laughlin state~\cite{girvinMagneto-roton1986}. In contrast, we find a very different behavior for $m=3,4$ at very small solenoid radii (orange and red curves in Figs.~\ref{fig:eps_q}(c)-(d)), where    $\epsilon^{-1}(\mathbf{q})$ becomes nearly independent of wave-vector, thus displaying the typical behavior of a simple dielectric. 

However, for certain intermediate radii at $m=3,4$ and the smallest at $m=2$, we have found that $\epsilon^{-1}(\mathbf{q})$ displays a complex behavior, where it remains nearly wave-vector independent up to wavevectors much smaller than typical interparticle distance, while rapidly plummeting to small values at much smaller $\mathbf{q}$ (see green curves in Figs.~\ref{fig:eps_q}(b)--(d)). Because of this complex dependence it is difficult to estimate directly $\epsilon^{-1}=\lim_{\mathbf q\to0}\epsilon^{-1}(\mathbf{q})$ from our finite size systems for these intermediate cases (green curves in Figs.~\ref{fig:eps_q}(b)--(d)). However, by assuming that the transition belongs to the BKT universality class, we conclude that they all are plasmas because the estimated $\epsilon^{-1}$ is always found below the universal value expected at BKT transition, as shown in Fig.~\ref{fig:eps_C}(b)-(d). Therefore, the positional correlations of Laughlin wavefunctions in this intermediate regime is analogous to a "bad plasma", i.e. a system which displays dielectric behavior up to a large distance compared to interparticle spacing, while behaving like a plasma at the ultimate longest distances.

\newsect{Anatomy of anyons} The mapping of the Laughlin anyon quasi-hole wavefunction onto a point impurity of "formal" bare charge $1/m$ embedded in the one component Coulomb gas \cite{laughlinAnomalous1983} also holds for our current setting. However, the physical charge of this quasi-particle is not this formal bare charge, but rather the total integrated change of the physical electron density of its screening cloud relative to the Laughlin ground state. Therefore, the physical charge of the quasi-hole is expected to be $q_{\rm anyon}=(1-\epsilon^{-1})/m$, which is only perfectly quantized in plasmas but changes continuously in dielectric states \cite{moitraInstability2026}. Nevertheless, even in plasmas with perfect charge quantization, due to the complex screening properties we have found, the shapes and sizes of these anyons can be highly anomalous and greatly differ from those in ordinary Landau levels specially in the regime of "bad plasma" behavior (green curves in Figs.~\ref{fig:eps_q}(a)--(d)). 

To investigate this, we consider the real space physical charge distribution of the quasi-hole within a linear response approximation given by \footnote{Since there is no continuous translational symmetry, the specific charge density profile depends on where exactly the quasi-hole is located within the unit cell. To bypass dealing with all these details, Eq.\eqref{eq:rho_qh} is obtained after averaging the charge density by moving the quasi-hole position, $\mathbf{R}_0$, over one unit cell: $
\overline{\delta\rho}_{\rm qh}(\mathbf{r})
= A_{\rm uc}^{-1}
\int_{\rm uc} d^2\mathbf{R}_0\,
\delta\rho_{\rm qh}
(\mathbf{r}+\mathbf{R}_0;\mathbf{R}_0)
$.}:    
\begin{equation}\label{eq:rho_qh}
\delta\rho_{\rm qh}(\mathbf{r})
= \frac{1}{m}
\int \frac{d^2\mathbf{q}}{(2\pi)^2}\,
e^{i\mathbf{q}\cdot\mathbf{r}}
\left[1-\epsilon^{-1}(\mathbf{q})\right].
\end{equation}

\noindent Figures~\ref{fig:eps_q}(e)--(h) show the quasi-hole charge accumulated up to a disk of radius $r$:  $Q(r)=\int_{|\mathbf{r}'|\leq r}d^2\mathbf{r}'\,\delta\rho_{\rm qh}(\mathbf{r}')$. For these plots we have used an extrapolation procedure of $\epsilon^{-1}(\mathbf{q})$ to the thermodynamic limit, which classifies specific cases into dielectric or plasma states depending on whether $\epsilon^{-1}$ at our smallest accessible values of $\mathbf{q}$ are below or above the BKT universal value $2/m$ (see Fig.~\ref{fig:eps_C}(a)--(d)) and extrapolates accordingly $\epsilon^{-1}(\mathbf{q})$ to smaller values of $\mathbf{q}$. We have also matched $\epsilon^{-1}(\mathbf{q})$ smoothly to its asymptotic analytic form at large $\mathbf{q}$ to avoid artificial ringing arising from the large $\mathbf{q}$ cutoff of our measured values (see Sec.~\ref{sec:SM_screening} of the SM~\cite{seesup} for more details). Figures~\ref{fig:eps_q}(e)--(h) illustrate the substantially different shapes of quasi-particles across the different regimes for the $m=1,2,3,4$ states. Most remarkably, for the bad plasmas (green curves) we observe an anomalously large quasi-particle size that far exceeds the interparticle distance and is even larger than our system sizes (sketched by the shaded gray area).

\newsect{Pseudo-localization and specific heat} The emergence of dielectric Laughlin states at very small radii is associated with a binding or localization transition of all electrons into the solenoids. These solenoids carry a charge of equal magnitude but opposite sign to the electrons, and thus upon binding they form the analogue of a classical neutral atom. To maintain a dielectric response, it is crucial that all the electrons localize at the solenoids, as any finite fraction of ionized charges would produce screening. However, our observations of a ``bad plasma" screening regime indicate that upon crossing the BKT transition only a small fraction of the electrons ``ionize'' while the majority remains bound to their solenoids, resulting in an anomalously dilute plasma that screens poorly, i.e. it displays screening lengths that are much larger than interparticle distance. Because of this, we refer to this intermediate complex regime of the quantum many-body Laughlin states as a "pseudo-localized" regime.

This behavior is consistent with that observed in the much more studied cases of the BKT transition of 2D two-component coulomb gases, where both the positive and negative are statistically fluctuating~\cite{LevinLiFisher1994,FisherLiLevin1995,Tellez2007CoulombGas,PapaTsvelik1999,kalinayThermodynamic2002}, and in the celebrated BKT transitions of 2D XY models where the Coulomb charges correspond to superfluid vortices~\cite{kosterlitzOrdering1973,kosterlitzThe1974,JoseEtAl1977,Kosterlitz2016Review}. These systems also display anomalously large correlation lengths above the BKT transition up to a higher temperature scale that can be roughly associated with a broad peak in the specific heat~\cite{vanhimbergenHelicity1981,JankeKleinert1986Villain,PapaTsvelik1999,nguyen2021superfluid,liKosterlitzThouless2020,huEvidence2020,jiangSolving2022}\footnote{Care must be exercised on many details of these analogies --- for example vortices in XY models are typically better approximated as being in an ensemble of fixed fugacity rather than the fixed particle number setting relevant for our case. }.

Figures~\ref{fig:eps_C}(e)--(h) show our calculations of the specific heat for the one-component classical Coulomb gas associated with our Laughlin state from $C_p=(\langle V^2\rangle-\langle V\rangle^2)/N_e$, where $V$ is the total classical potential energy (see Sec.~\ref{sec:SM_HMC} of the SM~\cite{seesup} for details). As shown in Figs.~\ref{fig:eps_C}(e)--(h), we have also found a broad peak of the specific heat at a solenoid radius that is larger than expected at the critical BKT transition point for the correlated Laughlin states corresponding to $m=2,3,4$.  

To discuss its significance, let us recall that the specific heat is related to entropy as $C_p=\left.T\,(\partial s/\partial T)\right|_{T=1/(2m)}$. These are ``dual'' classical entropy and specific heats, and should not be confused with the physical entropy and specific heat of the Laughlin quantum state which are of course zero \footnote{Analogously to how $\epsilon^{-1}(\mathbf{q})$ should not be confused with a physical dielectric response of the quantum state.}. Quantum mechanically this entropy, also known as {\it participation entropy}~\cite{StephanEtAl2009Shannon,LuitzEtAl2014Participation,zhaoUnconventional2025}, quantifies the lack of information associated with projective measurements of position, i.e. the entropy of the positional probability density $|\Psi|^2$. Therefore, the peak of the specific heat in Figs.~\ref{fig:eps_C}(e)--(h) signals a change of the positional order of electrons quantified by this entropy. This partial ordering of positions is precisely a consequence of the partial localization of electrons on the solenoids, and thus the peak of the specific heat can be interpreted as locating the crossover for the onset of the pseudo-localized regime.

\newsect{Summary, discussion and outlook}
We have shown that Laughlin wavefunctions in ideal Chern bands can display rich and complex modifications of their physical properties as the magnetic field becomes increasingly concentrated in thin solenoids. For our square lattice of solenoids with $m$ flux quanta, the $\nu=1/m$ Laughlin liquids display a plasma-to-dielectric transition for all the Laughlin states with $m\geq 3$ in which one electron localizes at every solenoid, forming the analogue of a neutral atom. For the celebrated $\nu=1/3$ state, this transition can be estimated to occur at a solenoid radius $\sigma/a \approx 0.18$, where the finite-size dielectric constant crosses the expected value at the BKT point $\epsilon_{BKT}^{-1}=2/3$ \footnote{Reference \cite{moitraInstability2026} incorrectly estimated the critical radius for $\nu=1/3$ from the schematic phase diagram of Ref.\cite{choquardInonization1989} which had a triangular lattice geometry. The corrected estimate based on this schematic diagram for the square lattice is $\sigma/a \approx 0.25$, which is closer to the one we observe in the square lattice.}. On the other hand, the finite-size dielectric constant for the $\nu=1/2$ bosonic Laughlin state increases as the solenoid radius is reduced but remains below the expected value of $\epsilon_{BKT}^{-1}=1$, which is consistent with this state remaining in a plasma for finite $\sigma/a$. However, it is expected to become critical as $\sigma/a\rightarrow 0$ \cite{moitraInstability2026}.

We have demonstrated a complex intermediate regime of "bad plasma" behavior for non-trivial Laughlin states with $m\geq2$ that separates their dielectric state from the "good plasma" behavior observed in their more common Lowest Landau level versions. We have argued that this "bad plasma" behavior arises from a "pseudo-localization" regime of electrons on the solenoids, namely a state where the majority of electrons are localized at the solenoids, and a smaller fraction is ionized, leading to an anomalously large screening length compared to typical interparticle distances. This leads to an anomalously large spatial extent of fractionally charged anyon excitations, even at $\nu=1/3$ in its pseudo-localized regime. 

Our study highlights many important open directions for future research. The dielectric Laughlin states we have investigated in ideal Aharonov-Casher Chern bands are exact ground states of ideal Hamiltonians~\cite{haldaneFractional1983,trugmanExact1985} and have been argued to be gapless  \cite{moitraInstability2026}, as has been demonstrated by direct exact diagonalization~\cite{IyerHigher2026}. However, the precise nature of the gapless modes therein is not fully understood, and our study underscores that there is likely a non-trivial evolution of collective modes of the Laughlin states as the pseudo-localized regime is crossed. Understanding the excitation spectrum of Laughlin liquids in ideal Chern bands with highly inhomogeneous magnetic fields remains, therefore, a major open problem. Another important open problem is to understand the impact of perturbations that destroy the "ideality" of the Chern band, such as periodic potentials, and the competing phases that might appear near dielectric Laughlin states. These are critical states of matter with continuously changing exponents \cite{moitraInstability2026} that might be analogous to Rokhsar-Kivelson points~\cite{ArdonneFendleyFradkin2004,FradkinEtAl2004RK,VishwanathBalentsSenthil2004,IsakovEtAl2011,HsuFradkin2013,yanHeight2022}.

Finally, we would like to discuss the experimental realization of these states. While a recent study~\cite{luebbekePlasma2026} has provided evidence that it is difficult to realize the transition into the dielectric Laughlin state in ideal Chern bands with one flux per unit cell which are relevant to most commonly available moir\'e platforms, an alternative route to experimental realization of this exotic transition is the discovery or engineering of systems with ideal Chern bands featuring a higher Skyrmion number or higher effective flux per unit cell, as proposed in Ref.~\cite{IyerHigher2026}. An ingenious proposal for this was put forth in Refs.~\cite{SarkarEtAl2025FlatBands, SarkarEtAl2025Vortexable}, which also illustrated the possibility of realizing ideal Chern bands with multiple fluxes per unit cell by exploiting materials with parabolic band touchings, such as Bernal bilayer graphene, under periodic strain patterns. Another strategy is the realization of magnetic moir\'e materials with a higher skyrmion number per unit cell, such as the CrBr$_3$/CrI$_3$ and CrI$_3$ platforms discussed in Refs.~\cite{GhaderJabakhanjiStroppa2022, JabakhanjiGhader2024}. A recent high-throughput investigation of alternative moir\'e materials~\cite{NakatsujiCanoCrepel2025} highlights that there is still a very large and promising landscape of materials awaiting to be experimentally discovered and investigated, where interesting platforms with similar properties to the ones we have highlighted could be found. Our study illustrates the fascinating and exotic properties that fractionalized states would have under such conditions and thus provides further impetus to experimentally realize these conditions in the future.

\newsect{Acknowledgments}
We would like to thank Saranyo Moitra, Qi Hu, Matthias Thamm, Matthias Gohlke, Anish Koley, Akihiro Ozawa, Tom Lübbeke, and Trithep Devakul for valuable discussions and Dung Xuan Nguyen, Bo Yang,  Marcello Dalmonte and Steven H. Simon for the constructive comments on the manuscript and for the suggested references. FXC, TTW and ZYM acknowledge the support from the Research Grants Council (RGC) of Hong Kong (Project Nos. AoE/P701/20, C7037-22GF, 17301924, 17301725, 17302026 and AoE/P-604/25-R), the ANR/RGC Joint Research Scheme sponsored by RGC of Hong Kong and the French National Research Agency (Project No. A\_HKU703/22), and the State Key Laboratory of Optical Quantum Materials at HKU. We thank the HPC2021 system under the Information Technology Services at the University of Hong Kong~\cite{hpc2021}, as well as the Beijing Paratera Tech Corp., Ltd~\cite{paratera} for providing HPC resources that have contributed to the research results reported in this paper. ISV acknowledges support by the Deutsche Forschungsgemeinschaft (DFG) through research grant project numbers 542614019; 518372354; 555335098.

\bibliographystyle{longapsrev4-2}
\bibliography{ref}

@article{devakulfreeze2025,
doi={10.36471/JCCM\_September\_2025\_01},
url={https://doi.org/10.36471/JCCM_September_2025_01},
author={Devakul, Trithep},
title={Can the $\nu$=1/3 Laughlin liquid freeze?},
journal={Journal Club for Condensed Matter Physics},
month={September},
year={2025}
}

@article{wang2026hybrid,
doi = {10.1088/1361-6633/ae70a7},
url = {https://doi.org/10.1088/1361-6633/ae70a7},
year = {2026},
month = {jun},
publisher = {IOP Publishing},
volume = {89},
number = {6},
pages = {068001},
author = {Wang, Ting-Tung and Quang Trung, Ha and Xu, Qianhui and Long, Min and Yang, Bo and Yang Meng, Zi},
title = {Hybrid Monte Carlo for fractional quantum Hall states},
journal = {Reports on Progress in Physics}
}

@ARTICLE{wangMany2026,
       author = {{Wang}, Ting-Tung and {Quang Trung}, Ha and {Xu}, Qianhui and {Long}, Min and {Yang}, Bo and {Meng}, Zi Yang},
        title = "{Many-Anyon Braiding in Non-Abelian Fractional Quantum Hall Effect with Hybrid Monte Carlo Simulation}",
      journal = {arXiv e-prints},
         year = 2026,
        month = aug,
          eid = {arXiv:2608.17424},
        pages = {arXiv:2608.17424},
          doi = {10.48550/arXiv.2608.17424},
archivePrefix = {arXiv},
       eprint = {2608.17424},
 primaryClass = {cond-mat.str-el},
       adsurl = {https://ui.adsabs.harvard.edu/abs/2026arXiv260817424W}
}

@article{moitraInstability2026,
  title = {Instability of Laughlin fractional quantum Hall liquids into gapless power-law correlated states with continuous exponents in ideal Chern bands: Rigorous results from plasma mapping},
  author = {Moitra, Saranyo and Sodemann Villadiego, Inti},
  journal = {Phys. Rev. B},
  volume = {113},
  issue = {16},
  pages = {L161102},
  numpages = {6},
  year = {2026},
  month = {Apr},
  publisher = {American Physical Society},
  doi = {10.1103/3y87-96dw},
  url = {https://link.aps.org/doi/10.1103/3y87-96dw}
}

@article{wangLattice2019,
  title = {Lattice Monte Carlo for quantum Hall states on a torus},
  author = {Wang, Jie and Geraedts, Scott D. and Rezayi, E. H. and Haldane, F. D. M.},
  journal = {Phys. Rev. B},
  volume = {99},
  issue = {12},
  pages = {125123},
  numpages = {13},
  year = {2019},
  month = {Mar},
  publisher = {American Physical Society},
  doi = {10.1103/PhysRevB.99.125123},
  url = {https://link.aps.org/doi/10.1103/PhysRevB.99.125123}
}

@article{laughlinAnomalous1983,
  title = {Anomalous Quantum Hall Effect: An Incompressible Quantum Fluid with Fractionally Charged Excitations},
  author = {Laughlin, R. B.},
  journal = {Phys. Rev. Lett.},
  volume = {50},
  issue = {18},
  pages = {1395--1398},
  numpages = {0},
  year = {1983},
  month = {May},
  publisher = {American Physical Society},
  doi = {10.1103/PhysRevLett.50.1395},
  url = {https://link.aps.org/doi/10.1103/PhysRevLett.50.1395}
}

@article{Cai2023_signature_fqah_mote2,
	title = {Signatures of fractional quantum anomalous Hall states in twisted MoTe2},
	author = {Cai, Jiaqi
	and Anderson, Eric
	and Wang, Chong
	and Zhang, Xiaowei
	and Liu, Xiaoyu
	and Holtzmann, William
	and Zhang, Yinong
	and Fan, Fengren
	and Taniguchi, Takashi
	and Watanabe, Kenji
	and Ran, Ying
	and Cao, Ting
	and Fu, Liang
	and Xiao, Di
	and Yao, Wang
	and Xu, Xiaodong},
	journal = {Nature},
	volume = {622},
	issue = {7981},
	pages = {63-68},
	year = {2023},
	month = {Oct},
	doi = {10.1038/s41586-023-06289-w},
	url = {https://doi.org/10.1038/s41586-023-06289-w}
}

@article{Park2023_observation_fqah_mote2,
	title = {Observation of fractionally quantized anomalous Hall effect},
	author = {Park, Heonjoon
	and Cai, Jiaqi
	and Anderson, Eric
	and Zhang, Yinong
	and Zhu, Jiayi
	and Liu, Xiaoyu
	and Wang, Chong
	and Holtzmann, William
	and Hu, Chaowei
	and Liu, Zhaoyu
	and Taniguchi, Takashi
	and Watanabe, Kenji
	and Chu, Jiun-Haw
	and Cao, Ting
	and Fu, Liang
	and Yao, Wang
	and Chang, Cui-Zu
	and Cobden, David
	and Xiao, Di
	and Xu, Xiaodong},
	journal = {Nature},
	volume = {622},
	issue = {7981},
	pages = {74-79},
	year = {2023},
	month = {Oct},
	doi = {10.1038/s41586-023-06536-0},
	url = {https://doi.org/10.1038/s41586-023-06536-0}
}

@article{Zeng2023_thermo_evidence_fqah_mote2,
	title = {Thermodynamic evidence of fractional Chern insulator in moir\'e MoTe$_2$},
	author = {Zeng, Yihang
	and Xia, Zhengchao
	and Kang, Kaifei
	and Zhu, Jiacheng
	and Kn\"uppel, Patrick
	and Vaswani, Chirag
	and Watanabe, Kenji
	and Taniguchi, Takashi
	and Mak, Kin Fai
	and Shan, Jie},
	journal = {Nature},
	volume = {622},
	issue = {7981},
	pages = {69-73},
	year = {2023},
	month = {Oct},
	doi = {10.1038/s41586-023-06452-3},
	url = {https://doi.org/10.1038/s41586-023-06452-3}
}

@article{Xu2023_Observation_FQAH_tMote2,
	title = {Observation of Integer and Fractional Quantum Anomalous Hall Effects in Twisted Bilayer ${\mathrm{MoTe}}_{2}$},
	author = {Xu, Fan and Sun, Zheng and Jia, Tongtong and Liu, Chang and Xu, Cheng and Li, Chushan and Gu, Yu and Watanabe, Kenji and Taniguchi, Takashi and Tong, Bingbing and Jia, Jinfeng and Shi, Zhiwen and Jiang, Shengwei and Zhang, Yang and Liu, Xiaoxue and Li, Tingxin},
	journal = {Phys. Rev. X},
	volume = {13},
	issue = {3},
	pages = {031037},
	numpages = {12},
	year = {2023},
	month = {Sep},
	publisher = {American Physical Society},
	doi = {10.1103/PhysRevX.13.031037},
	url = {https://link.aps.org/doi/10.1103/PhysRevX.13.031037}
}

@article{Lu2024_FQAH_multilayer_graphene,
	title = {Fractional quantum anomalous Hall effect in multilayer graphene},
	author = {Lu, Zhengguang
	and Han, Tonghang
	and Yao, Yuxuan
	and Reddy, Aidan P.
	and Yang, Jixiang
	and Seo, Junseok
	and Watanabe, Kenji
	and Taniguchi, Takashi
	and Fu, Liang
	and Ju, Long},
	journal = {Nature},
	volume = {626},
	issue = {8000},
	pages = {759-764},
	year = {2024},
	month = {Feb},
	doi = {10.1038/s41586-023-07010-7},
	url = {https://doi.org/10.1038/s41586-023-07010-7}
}

@article{luExtended2025,
author = {Lu, Zhengguang and Han, Tonghang and Yao, Yuxuan and Hadjri, Zach and Yang, Jixiang and Seo, Junseok and Shi, Lihan and Ye, Shenyong and Watanabe, Kenji and Taniguchi, Takashi and Ju, Long},
year = {2025},
title = {Extended quantum anomalous Hall states in graphene/hBN moiré superlattices},
journal = {Nature},
pages = {1090 - 1095},
volume = {637},
url = {https://doi.org/10.1038/s41586-024-08470-1},
doi = {10.1038/s41586-024-08470-1}
}

@article{park2025observation,
author = {Park, Heonjoon and Li, Weijie and Hu, Chaowei and Beach, Christiano and Gonçalves, Miguel and Mendez-Valderrama, Juan Felipe and Herzog-Arbeitman, Jonah and Taniguchi, Takashi and Watanabe, Kenji and Cobden, David and Fu, Liang and Bernevig, B. Andrei and Regnault, Nicolas and Chu, Jiun-Haw and Xiao, Di and Xu, Xiaodong},
year = {2026},
title = {Observation of dissipationless fractional Chern insulator},
journal = {Nature Physics},
pages = {389 - 395},
volume = {22},
url = {https://doi.org/10.1038/s41567-025-03167-2},
doi = {10.1038/s41567-025-03167-2}
}

@ARTICLE{xuSignatures2025,
       author = {{Xu}, Fan and {Sun}, Zheng and {Li}, Jiayi and {Zheng}, Ce and {Xu}, Cheng and {Gao}, Jingjing and {Jia}, Tongtong and {Su}, Yanfei and {Watanabe}, Kenji and {Taniguchi}, Takashi and {Tong}, Bingbing and {Lu}, Li and {Jia}, Jinfeng and {Shi}, Zhiwen and {Jiang}, Shengwei and {Lin}, Junhao and {Zhang}, Yuanbo and {Zhang}, Yang and {Lei}, Shiming and {Liu}, Xiaoxue and {Li}, Tingxin},
        title = "{Signatures of unconventional superconductivity near reentrant and fractional quantum anomalous Hall insulators}",
      journal = {arXiv e-prints},
         year = 2025,
        month = apr,
          eid = {arXiv:2504.06972},
        pages = {arXiv:2504.06972},
          doi = {10.48550/arXiv.2504.06972},
archivePrefix = {arXiv},
       eprint = {2504.06972},
 primaryClass = {cond-mat.mes-hall},
       adsurl = {https://ui.adsabs.harvard.edu/abs/2025arXiv250406972X}
}

@article{aharonovGround1979,
  title = {Ground state of a spin-\textonehalf{} charged particle in a two-dimensional magnetic field},
  author = {Aharonov, Y. and Casher, A.},
  journal = {Phys. Rev. A},
  volume = {19},
  issue = {6},
  pages = {2461--2462},
  numpages = {0},
  year = {1979},
  month = {Jun},
  publisher = {American Physical Society},
  doi = {10.1103/PhysRevA.19.2461},
  url = {https://link.aps.org/doi/10.1103/PhysRevA.19.2461}
}

@article{nguyen2021superfluid,
  title     = {Superfluid Transition and Specific Heat of the {2D} {x-y} Model: Monte Carlo Simulation},
  author    = {Nguyen, Phong H. and Boninsegni, Massimo},
  journal   = {Applied Sciences},
  volume    = {11},
  number    = {11},
  pages     = {4931},
  year      = {2021},
  month     = {May},
  publisher = {MDPI},
  doi       = {10.3390/app11114931},
  url       = {https://doi.org/10.3390/app11114931}
}

@article{haldane1985periodic,
  title   = {Periodic {Laughlin-Jastrow} Wave Functions for the Fractional Quantized Hall Effect},
  author  = {Haldane, F. D. M. and Rezayi, E. H.},
  journal = {Physical Review B},
  volume  = {31},
  number  = {4},
  pages   = {2529--2531},
  year    = {1985},
  month   = {Feb},
  doi     = {10.1103/PhysRevB.31.2529},
  url     = {https://doi.org/10.1103/PhysRevB.31.2529}
}

@article{morfMonte1986,
  title = {Monte Carlo evaluation of trial wave functions for the fractional quantized Hall effect: Disk geometry},
  author = {Morf, R. and Halperin, B. I.},
  journal = {Phys. Rev. B},
  volume = {33},
  issue = {4},
  pages = {2221--2246},
  numpages = {0},
  year = {1986},
  month = {Feb},
  publisher = {American Physical Society},
  doi = {10.1103/PhysRevB.33.2221},
  url = {https://link.aps.org/doi/10.1103/PhysRevB.33.2221}
}

@article{ciftjaMonte2003,
  title = {Monte Carlo simulation method for Laughlin-like states in a disk geometry},
  author = {Ciftja, Orion and Wexler, Carlos},
  journal = {Phys. Rev. B},
  volume = {67},
  issue = {7},
  pages = {075304},
  numpages = {8},
  year = {2003},
  month = {Feb},
  publisher = {American Physical Society},
  doi = {10.1103/PhysRevB.67.075304},
  url = {https://link.aps.org/doi/10.1103/PhysRevB.67.075304}
}

@article{shiAdiabatic2024,
  title = {Adiabatic approximation and Aharonov-Casher bands in twisted homobilayer transition metal dichalcogenides},
  author = {Shi, Jingtian and Morales-Dur{\'a}n, Nicol{\'a}s and Khalaf, Eslam and MacDonald, A. H.},
  journal = {Phys. Rev. B},
  volume = {110},
  issue = {3},
  pages = {035130},
  numpages = {17},
  year = {2024},
  month = {Jul},
  publisher = {American Physical Society},
  doi = {10.1103/PhysRevB.110.035130},
  url = {https://link.aps.org/doi/10.1103/PhysRevB.110.035130}
}

@article{clerouin2Dclassical1987,
  title = {Two-dimensional classical electron gas in a periodic field: Delocalization and dielectric-plasma transition},
  author = {Clerouin, Jean and Hansen, Jean-Pierre and Piller, Bernard},
  journal = {Phys. Rev. A},
  volume = {36},
  issue = {6},
  pages = {2793--2810},
  numpages = {0},
  year = {1987},
  month = {Sep},
  publisher = {American Physical Society},
  doi = {10.1103/PhysRevA.36.2793},
  url = {https://link.aps.org/doi/10.1103/PhysRevA.36.2793}
}

@article{AlastueyComment1988,
  title = {Comment on ``Two-dimensional classical electron gas in a periodic field: Delocalization and dielectric-plasma transition''},
  author = {Alastuey, A. and Cornu, F. and Jancovici, B.},
  journal = {Phys. Rev. A},
  volume = {38},
  issue = {9},
  pages = {4916--4918},
  numpages = {0},
  year = {1988},
  month = {Nov},
  publisher = {American Physical Society},
  doi = {10.1103/PhysRevA.38.4916},
  url = {https://link.aps.org/doi/10.1103/PhysRevA.38.4916}
}

@article{choquardInonization1989,
  title = {Ionization and phase diagram of classical Thomson atoms on a triangular lattice},
  author = {Choquard, Philippe and Piller, Bernard and Rentsch, Ren{\'e} and Cl{\'e}rouin, Jean and Hansen, Jean-Pierre},
  journal = {Phys. Rev. A},
  volume = {40},
  issue = {2},
  pages = {931--945},
  numpages = {0},
  year = {1989},
  month = {Jul},
  publisher = {American Physical Society},
  doi = {10.1103/PhysRevA.40.931},
  url = {https://link.aps.org/doi/10.1103/PhysRevA.40.931}
}

@article{Ji2024LocalProbe,
  author        = {Ji, Zhurun and Park, Heonjoon and Barber, Mark E. and
                   Hu, Chaowei and Watanabe, Kenji and Taniguchi, Takashi and
                   Chu, Jiun-Haw and Xu, Xiaodong and Shen, Zhi-xun},
  title         = {Local probe of bulk and edge states in a fractional {Chern} insulator},
  journal       = {Nature},
  volume        = {635},
  pages         = {578--583},
  year          = {2024},
  doi           = {10.1038/s41586-024-08092-7},
  eprint        = {2404.07157},
  archivePrefix = {arXiv},
  primaryClass  = {cond-mat.str-el},
  url           = {https://doi.org/10.1038/s41586-024-08092-7}
}

@article{Butler2026FractionalGapless,
  author        = {Butler, Jackson P. and Han, Tonghang and DiFabbio, Andrew and
                   Hadjri, Zach and Aitken, Emily and Watanabe, Kenji and
                   Taniguchi, Takashi and Ju, Long and Ashoori, Raymond C.},
  title         = {{1/3} Fractional and Gapless Integer Quantum Anomalous {Hall}
                   States in Rhombohedral Graphene},
  journal       = {arXiv e-prints},
  year          = {2026},
  eprint        = {2606.06450},
  archivePrefix = {arXiv},
  primaryClass  = {cond-mat.mes-hall},
  doi           = {10.48550/arXiv.2606.06450},
  url           = {https://arxiv.org/abs/2606.06450}
}

@article{Hadjri2026QuantumTransitions,
  author        = {Hadjri, Zach and Yue, Xinlei and Han, Tonghang and
                   Yao, Yuxuan and Lu, Zhengguang and Ye, Shenyong and
                   Seo, Junseok and Yang, Jixiang and Watanabe, Kenji and
                   Taniguchi, Takashi and Fu, Liang and Stern, Ady and Ju, Long},
  title         = {Quantum Phase Transitions and Fractional Quantized Anomalous
                   {Hall} Insulators in Rhombohedral Graphene},
  journal       = {arXiv e-prints},
  year          = {2026},
  eprint        = {2609.09422},
  archivePrefix = {arXiv},
  primaryClass  = {cond-mat.mes-hall},
  doi           = {10.48550/arXiv.2609.09422},
  url           = {https://arxiv.org/abs/2609.09422}
}

@ARTICLE{paratera,
journal={Beijing PARATERA
Tech CO.,Ltd},
url = {https://cloud.paratera.com}
}

@article{hpc2021,
journal={HPC2021, Information Technology Services, The University of Hong Kong},
url={https://hpc.hku.hk/hpc/hpc2021/}
}

@article{Sun2011_flat_chern_band,
	title = {Nearly Flatbands with Nontrivial Topology},
	author = {Sun, Kai and Gu, Zhengcheng and Katsura, Hosho and Das Sarma, S.},
	journal = {Phys. Rev. Lett.},
	volume = {106},
	issue = {23},
	pages = {236803},
	numpages = {4},
	year = {2011},
	month = {Jun},
	publisher = {American Physical Society},
	doi = {10.1103/PhysRevLett.106.236803},
	url = {https://link.aps.org/doi/10.1103/PhysRevLett.106.236803}
}

@article{Neupert2011_flat_chern_band,
	title = {Fractional Quantum Hall States at Zero Magnetic Field},
	author = {Neupert, Titus and Santos, Luiz and Chamon, Claudio and Mudry, Christopher},
	journal = {Phys. Rev. Lett.},
	volume = {106},
	issue = {23},
	pages = {236804},
	numpages = {4},
	year = {2011},
	month = {Jun},
	publisher = {American Physical Society},
	doi = {10.1103/PhysRevLett.106.236804},
	url = {https://link.aps.org/doi/10.1103/PhysRevLett.106.236804}
}

@article{Tang2011_flat_chern_band,
	title = {High-Temperature Fractional Quantum Hall States},
	author = {Tang, Evelyn and Mei, Jia-Wei and Wen, Xiao-Gang},
	journal = {Phys. Rev. Lett.},
	volume = {106},
	issue = {23},
	pages = {236802},
	numpages = {4},
	year = {2011},
	month = {Jun},
	publisher = {American Physical Society},
	doi = {10.1103/PhysRevLett.106.236802},
	url = {https://link.aps.org/doi/10.1103/PhysRevLett.106.236802}
}

@article{Regnault2011_FCI,
	title = {Fractional Chern Insulator},
	author = {Regnault, N. and Bernevig, B. Andrei},
	journal = {Phys. Rev. X},
	volume = {1},
	issue = {2},
	pages = {021014},
	numpages = {14},
	year = {2011},
	month = {Dec},
	publisher = {American Physical Society},
	doi = {10.1103/PhysRevX.1.021014},
	url = {https://link.aps.org/doi/10.1103/PhysRevX.1.021014}
}

@article{Sheng2011_FQAH_checkerboard_fermion,
	title = {Fractional quantum Hall effect in the absence of Landau levels},
	author = {Sheng, D.N.
	and Gu, Zheng-Cheng
	and Sun, Kai
	and Sheng, L.},
	journal = {Nature Communications},
	volume = {2},
	issue = {1},
	pages = {389},
	year = {2011},
	month = {Jul},
	doi = {10.1038/ncomms1380},
	url = {https://doi.org/10.1038/ncomms1380}
}

@article{Roy2014_band_geometry_fci,
	title = {Band geometry of fractional topological insulators},
	author = {Roy, Rahul},
	journal = {Phys. Rev. B},
	volume = {90},
	issue = {16},
	pages = {165139},
	numpages = {7},
	year = {2014},
	month = {Oct},
	publisher = {American Physical Society},
	doi = {10.1103/PhysRevB.90.165139},
	url = {https://link.aps.org/doi/10.1103/PhysRevB.90.165139}
}

@article{luContinuous2026,
title = {Continuous transition and gapless roton inside fractional quantum anomalous Hall states},
journal = {Newton},
volume = {2},
number = {2},
pages = {100300},
year = {2026},
issn = {2950-6360},
doi = {https://doi.org/10.1016/j.newton.2025.100300},
url = {https://www.sciencedirect.com/science/article/pii/S2950636025002920},
author = {Hongyu Lu and Han-Qing Wu and Bin-Bin Chen and Zi Yang Meng},
}

@article{Lu_FQAH_thermodynamic2024,
  title = {Thermodynamic Response and Neutral Excitations in Integer and Fractional Quantum Anomalous Hall States Emerging from Correlated Flat Bands},
  author = {Lu, Hongyu and Chen, Bin-Bin and Wu, Han-Qing and Sun, Kai and Meng, Zi Yang},
  journal = {Phys. Rev. Lett.},
  volume = {132},
  issue = {23},
  pages = {236502},
  numpages = {7},
  year = {2024},
  month = {Jun},
  publisher = {American Physical Society},
  doi = {10.1103/PhysRevLett.132.236502},
  url = {https://link.aps.org/doi/10.1103/PhysRevLett.132.236502}
}

@article{longChiral2026,
doi = {10.1088/1361-6633/ae8369},
url = {https://doi.org/10.1088/1361-6633/ae8369},
year = {2026},
month = {jul},
publisher = {IOP Publishing},
volume = {89},
number = {7},
pages = {078001},
author = {Long, Min and Bacciconi, Zeno and Lu, Hongyu and Xavier, Hernan B and Yang Meng, Zi and Dalmonte, Marcello},
title = {Chiral graviton modes in fermionic fractional Chern insulators},
journal = {Reports on Progress in Physics}
}

@article{lufractional2024,
doi = {10.1088/1361-6633/ad7640},
url = {https://doi.org/10.1088/1361-6633/ad7640},
year = {2024},
month = {sep},
publisher = {IOP Publishing},
volume = {87},
number = {10},
pages = {108003},
author = {Lu, Hongyu and Wu, Han-Qing and Chen, Bin-Bin and Sun, Kai and Yang Meng, Zi},
title = {From fractional quantum anomalous Hall smectics to polar smectic metals: nontrivial interplay between electronic liquid crystal order and topological order in correlated topological flat bands},
journal = {Reports on Progress in Physics}
}

@ARTICLE{luInteraction2024,
       author = {{Lu}, Hongyu and {Wu}, Han-Qing and {Chen}, Bin-Bin and {Sun}, Kai and {Meng}, Zi Yang},
        title = "{Interaction-driven Roton Condensation in C = 2/3 Fractional Quantum Anomalous Hall State}",
      journal = {arXiv e-prints},
         year = 2024,
        month = mar,
          eid = {arXiv:2403.03258},
        pages = {arXiv:2403.03258},
          doi = {10.48550/arXiv.2403.03258},
archivePrefix = {arXiv},
       eprint = {2403.03258},
 primaryClass = {cond-mat.str-el},
       adsurl = {https://ui.adsabs.harvard.edu/abs/2024arXiv240303258L}
}

@article{luContinuous2025,
  title = {Continuous Transition between Bosonic Fractional Chern Insulator and Superfluid},
  author = {Lu, Hongyu and Wu, Han-Qing and Chen, Bin-Bin and Meng, Zi Yang},
  journal = {Phys. Rev. Lett.},
  volume = {134},
  issue = {7},
  pages = {076601},
  numpages = {7},
  year = {2025},
  month = {Feb},
  publisher = {American Physical Society},
  doi = {10.1103/PhysRevLett.134.076601},
  url = {https://link.aps.org/doi/10.1103/PhysRevLett.134.076601}
}

@article{longSpectra2026,
  title = {Spectra of magnetoroton and chiral graviton modes of the fractional Chern insulator},
  author = {Long, Min and Lu, Hongyu and Wu, Han-Qing and Meng, Zi Yang},
  journal = {Phys. Rev. B},
  volume = {113},
  issue = {4},
  pages = {L041108},
  numpages = {7},
  year = {2026},
  month = {Jan},
  publisher = {American Physical Society},
  doi = {10.1103/bjrf-b8s9},
  url = {https://link.aps.org/doi/10.1103/bjrf-b8s9}
}

@misc{seesup,
  note = {See Supplemental Material for details of the Hybrid Monte Carlo algorithm and the reconstruction of inverse dielectric constant in the momentum-space, as well as the cumulative screening response in real-space.}
}

@article{liSpontaneous2021,
  title = {Spontaneous fractional {C}hern insulators in transition metal dichalcogenide moir\'e superlattices},
  author = {Li, Heqiu and Kumar, Utkarsh and Sun, Kai and Lin, Shi-Zeng},
  journal = {Phys. Rev. Res.},
  volume = {3},
  issue = {3},
  pages = {L032070},
  year = {2021},
  publisher = {American Physical Society},
  doi = {10.1103/PhysRevResearch.3.L032070},
  url = {https://link.aps.org/doi/10.1103/PhysRevResearch.3.L032070}
}

@article{devakulMagic2021,
  title = {Magic in twisted transition metal dichalcogenide bilayers},
  author = {Devakul, Trithep and Cr{\'e}pel, Valentin and Zhang, Yang and Fu, Liang},
  journal = {Nature Communications},
  volume = {12},
  pages = {6730},
  year = {2021},
  doi = {10.1038/s41467-021-27042-9},
  url = {https://doi.org/10.1038/s41467-021-27042-9}
}

@article{crepelAnomalous2023,
  title = {Anomalous {H}all metal and fractional {C}hern insulator in twisted transition metal dichalcogenides},
  author = {Cr{\'e}pel, Valentin and Fu, Liang},
  journal = {Phys. Rev. B},
  volume = {107},
  issue = {20},
  pages = {L201109},
  year = {2023},
  publisher = {American Physical Society},
  doi = {10.1103/PhysRevB.107.L201109},
  url = {https://link.aps.org/doi/10.1103/PhysRevB.107.L201109}
}

@article{reddyFractional2023,
  title = {Fractional quantum anomalous {H}all states in twisted bilayer ${\mathrm{MoTe}}_{2}$ and ${\mathrm{WSe}}_{2}$},
  author = {Reddy, Aidan P. and Alsallom, Faisal and Zhang, Yang and Devakul, Trithep and Fu, Liang},
  journal = {Phys. Rev. B},
  volume = {108},
  issue = {8},
  pages = {085117},
  year = {2023},
  publisher = {American Physical Society},
  doi = {10.1103/PhysRevB.108.085117},
  url = {https://link.aps.org/doi/10.1103/PhysRevB.108.085117}
}

@article{wangFractional2024,
  title = {Fractional {C}hern Insulator in Twisted Bilayer ${\mathrm{MoTe}}_{2}$},
  author = {Wang, Chong and Zhang, Xiao-Wei and Liu, Xiaoyu and He, Yuchi and Xu, Xiaodong and Ran, Ying and Cao, Ting and Xiao, Di},
  journal = {Phys. Rev. Lett.},
  volume = {132},
  issue = {3},
  pages = {036501},
  year = {2024},
  publisher = {American Physical Society},
  doi = {10.1103/PhysRevLett.132.036501},
  url = {https://link.aps.org/doi/10.1103/PhysRevLett.132.036501}
}

@article{dongComposite2023,
  title = {Composite {F}ermi Liquid at Zero Magnetic Field in Twisted ${\mathrm{MoTe}}_{2}$},
  author = {Dong, Junkai and Wang, Jie and Ledwith, Patrick J. and Vishwanath, Ashvin and Parker, Daniel E.},
  journal = {Phys. Rev. Lett.},
  volume = {131},
  issue = {13},
  pages = {136502},
  year = {2023},
  publisher = {American Physical Society},
  doi = {10.1103/PhysRevLett.131.136502},
  url = {https://link.aps.org/doi/10.1103/PhysRevLett.131.136502}
}

@article{yuFractional2024,
  title = {Fractional {C}hern insulators versus nonmagnetic states in twisted bilayer ${\mathrm{MoTe}}_{2}$},
  author = {Yu, Jiabin and Herzog-Arbeitman, Jonah and Wang, Minxuan and Vafek, Oskar and Bernevig, B. Andrei and Regnault, Nicolas},
  journal = {Phys. Rev. B},
  volume = {109},
  issue = {4},
  pages = {045147},
  year = {2024},
  publisher = {American Physical Society},
  doi = {10.1103/PhysRevB.109.045147},
  url = {https://link.aps.org/doi/10.1103/PhysRevB.109.045147}
}

@article{dongTheory2024,
  title = {Theory of Quantum Anomalous {H}all Phases in Pentalayer Rhombohedral Graphene Moir\'e Structures},
  author = {Dong, Zhihuan and Patri, Adarsh S. and Senthil, T.},
  journal = {Phys. Rev. Lett.},
  volume = {133},
  issue = {20},
  pages = {206502},
  year = {2024},
  publisher = {American Physical Society},
  doi = {10.1103/PhysRevLett.133.206502},
  url = {https://link.aps.org/doi/10.1103/PhysRevLett.133.206502}
}

@article{dongAnomalous2024,
  title = {Anomalous {H}all Crystals in Rhombohedral Multilayer Graphene. {I}. Interaction-Driven {C}hern Bands and Fractional Quantum {H}all States at Zero Magnetic Field},
  author = {Dong, Junkai and Wang, Taige and Wang, Tianle and Soejima, Tomohiro and Zaletel, Michael P. and Vishwanath, Ashvin and Parker, Daniel E.},
  journal = {Phys. Rev. Lett.},
  volume = {133},
  issue = {20},
  pages = {206503},
  year = {2024},
  publisher = {American Physical Society},
  doi = {10.1103/PhysRevLett.133.206503},
  url = {https://link.aps.org/doi/10.1103/PhysRevLett.133.206503}
}

@article{zhouFractional2024,
  title = {Fractional Quantum Anomalous {H}all Effect in Rhombohedral Multilayer Graphene in the Moir\'eless Limit},
  author = {Zhou, Boran and Yang, Hui and Zhang, Ya-Hui},
  journal = {Phys. Rev. Lett.},
  volume = {133},
  issue = {20},
  pages = {206504},
  year = {2024},
  publisher = {American Physical Society},
  doi = {10.1103/PhysRevLett.133.206504},
  url = {https://link.aps.org/doi/10.1103/PhysRevLett.133.206504}
}

@article{juThe2024,
  title = {The fractional quantum anomalous {H}all effect},
  author = {Ju, Long and MacDonald, Allan H. and Mak, Kin Fai and Shan, Jie and Xu, Xiaodong},
  journal = {Nature Reviews Materials},
  volume = {9},
  number = {7},
  pages = {455--459},
  year = {2024},
  doi = {10.1038/s41578-024-00694-x},
  url = {https://doi.org/10.1038/s41578-024-00694-x}
}

@article{hanSignatures2025,
  title = {Signatures of chiral superconductivity in rhombohedral graphene},
  author = {Han, Tonghang and Lu, Zhengguang and Hadjri, Zach and Shi, Lihan and Wu, Zhenghan and Xu, Wei and Yao, Yuxuan and Cotten, Armel A. and Sharifi Sedeh, Omid and Weldeyesus, Henok and Yang, Jixiang and Seo, Junseok and Ye, Shenyong and Zhou, Muyang and Liu, Haoyang and Shi, Gang and Hua, Zhenqi and Watanabe, Kenji and Taniguchi, Takashi and Xiong, Peng and Zumb{\"u}hl, Dominik M. and Fu, Liang and Ju, Long},
  journal = {Nature},
  volume = {643},
  number = {8072},
  pages = {654--661},
  year = {2025},
  doi = {10.1038/s41586-025-09169-7},
  url = {https://doi.org/10.1038/s41586-025-09169-7}
}

@article{choiSuperconductivity2025,
  title = {Superconductivity and quantized anomalous {H}all effect in rhombohedral graphene},
  author = {Choi, Youngjoon and Choi, Ysun and Valentini, Marco and Patterson, Caitlin L. and Holleis, Ludwig F. W. and Sheekey, Owen I. and Stoyanov, Hari and Cheng, Xiang and Taniguchi, Takashi and Watanabe, Kenji and Young, Andrea F.},
  journal = {Nature},
  volume = {639},
  number = {8054},
  pages = {342--347},
  year = {2025},
  doi = {10.1038/s41586-025-08621-y},
  url = {https://doi.org/10.1038/s41586-025-08621-y}
}

@article{shiDoping2025,
  title = {Doping a Fractional Quantum Anomalous {H}all Insulator},
  author = {Shi, Zhengyan Darius and Senthil, T.},
  journal = {Phys. Rev. X},
  volume = {15},
  issue = {3},
  pages = {031069},
  year = {2025},
  publisher = {American Physical Society},
  doi = {10.1103/kcm5-hx56},
  url = {https://link.aps.org/doi/10.1103/kcm5-hx56}
}

@article{jacksonGeometric2015,
  title = {Geometric stability of topological lattice phases},
  author = {Jackson, Thomas S. and M{\"o}ller, Gunnar and Roy, Rahul},
  journal = {Nature Communications},
  volume = {6},
  pages = {8629},
  year = {2015},
  doi = {10.1038/ncomms9629},
  url = {https://doi.org/10.1038/ncomms9629}
}

@article{claassenPosition2015,
  title = {Position-Momentum Duality and Fractional Quantum {H}all Effect in {C}hern Insulators},
  author = {Claassen, Martin and Lee, Ching Hua and Thomale, Ronny and Qi, Xiao-Liang and Devereaux, Thomas P.},
  journal = {Phys. Rev. Lett.},
  volume = {114},
  issue = {23},
  pages = {236802},
  year = {2015},
  publisher = {American Physical Society},
  doi = {10.1103/PhysRevLett.114.236802},
  url = {https://link.aps.org/doi/10.1103/PhysRevLett.114.236802}
}

@article{tarnopolskyOrigin2019,
  title = {Origin of Magic Angles in Twisted Bilayer Graphene},
  author = {Tarnopolsky, Grigory and Kruchkov, Alex Jura and Vishwanath, Ashvin},
  journal = {Phys. Rev. Lett.},
  volume = {122},
  issue = {10},
  pages = {106405},
  year = {2019},
  publisher = {American Physical Society},
  doi = {10.1103/PhysRevLett.122.106405},
  url = {https://link.aps.org/doi/10.1103/PhysRevLett.122.106405}
}

@article{ledwithFractional2020,
  title = {Fractional {C}hern insulator states in twisted bilayer graphene: An analytical approach},
  author = {Ledwith, Patrick J. and Tarnopolsky, Grigory and Khalaf, Eslam and Vishwanath, Ashvin},
  journal = {Phys. Rev. Res.},
  volume = {2},
  issue = {2},
  pages = {023237},
  year = {2020},
  publisher = {American Physical Society},
  doi = {10.1103/PhysRevResearch.2.023237},
  url = {https://link.aps.org/doi/10.1103/PhysRevResearch.2.023237}
}

@article{wangExact2021,
  title = {Exact {L}andau Level Description of Geometry and Interaction in a Flatband},
  author = {Wang, Jie and Cano, Jennifer and Millis, Andrew J. and Liu, Zhao and Yang, Bo},
  journal = {Phys. Rev. Lett.},
  volume = {127},
  issue = {24},
  pages = {246403},
  year = {2021},
  publisher = {American Physical Society},
  doi = {10.1103/PhysRevLett.127.246403},
  url = {https://link.aps.org/doi/10.1103/PhysRevLett.127.246403}
}

@article{ozawaRelations2021,
  title = {Relations between topology and the quantum metric for {C}hern insulators},
  author = {Ozawa, Tomoki and Mera, Bruno},
  journal = {Phys. Rev. B},
  volume = {104},
  issue = {4},
  pages = {045103},
  year = {2021},
  publisher = {American Physical Society},
  doi = {10.1103/PhysRevB.104.045103},
  url = {https://link.aps.org/doi/10.1103/PhysRevB.104.045103}
}

@article{meraKahler2021,
  title = {K{\"a}hler geometry and {C}hern insulators: Relations between topology and the quantum metric},
  author = {Mera, Bruno and Ozawa, Tomoki},
  journal = {Phys. Rev. B},
  volume = {104},
  issue = {4},
  pages = {045104},
  year = {2021},
  publisher = {American Physical Society},
  doi = {10.1103/PhysRevB.104.045104},
  url = {https://link.aps.org/doi/10.1103/PhysRevB.104.045104}
}

@article{ledwithVortexability2023,
  title = {Vortexability: A unifying criterion for ideal fractional {C}hern insulators},
  author = {Ledwith, Patrick J. and Vishwanath, Ashvin and Parker, Daniel E.},
  journal = {Phys. Rev. B},
  volume = {108},
  issue = {20},
  pages = {205144},
  year = {2023},
  publisher = {American Physical Society},
  doi = {10.1103/PhysRevB.108.205144},
  url = {https://link.aps.org/doi/10.1103/PhysRevB.108.205144}
}

@article{estienneIdeal2023,
  title = {Ideal {C}hern bands as {L}andau levels in curved space},
  author = {Estienne, Benoit and Regnault, Nicolas and Cr{\'e}pel, Valentin},
  journal = {Phys. Rev. Res.},
  volume = {5},
  issue = {3},
  pages = {L032048},
  year = {2023},
  publisher = {American Physical Society},
  doi = {10.1103/PhysRevResearch.5.L032048},
  url = {https://link.aps.org/doi/10.1103/PhysRevResearch.5.L032048}
}

@article{moralesMagic2024,
  title = {Magic Angles and Fractional {C}hern Insulators in Twisted Homobilayer Transition Metal Dichalcogenides},
  author = {Morales-Dur{\'a}n, Nicol{\'a}s and Wei, Nemin and Shi, Jingtian and MacDonald, Allan H.},
  journal = {Phys. Rev. Lett.},
  volume = {132},
  issue = {9},
  pages = {096602},
  year = {2024},
  publisher = {American Physical Society},
  doi = {10.1103/PhysRevLett.132.096602},
  url = {https://link.aps.org/doi/10.1103/PhysRevLett.132.096602}
}

@article{liVariational2025,
  title = {Variational mapping of {C}hern bands to {L}andau levels: Application to fractional {C}hern insulators in twisted ${\mathrm{MoTe}}_{2}$},
  author = {Li, Bohao and Wu, Fengcheng},
  journal = {Phys. Rev. B},
  volume = {111},
  issue = {12},
  pages = {125122},
  year = {2025},
  publisher = {American Physical Society},
  doi = {10.1103/PhysRevB.111.125122},
  url = {https://link.aps.org/doi/10.1103/PhysRevB.111.125122}
}

@article{tanParent2024,
  title = {Parent {B}erry Curvature and the Ideal Anomalous {H}all Crystal},
  author = {Tan, Tixuan and Devakul, Trithep},
  journal = {Phys. Rev. X},
  volume = {14},
  issue = {4},
  pages = {041040},
  year = {2024},
  publisher = {American Physical Society},
  doi = {10.1103/PhysRevX.14.041040},
  url = {https://link.aps.org/doi/10.1103/PhysRevX.14.041040}
}

@article{tanVariational2025,
  title = {Variational Wave-Function Analysis of the Fractional Anomalous {H}all Crystal},
  author = {Tan, Tixuan and May-Mann, Julian and Devakul, Trithep},
  journal = {Phys. Rev. Lett.},
  volume = {135},
  issue = {3},
  pages = {036604},
  year = {2025},
  publisher = {American Physical Society},
  doi = {10.1103/dd2d-kk3w},
  url = {https://link.aps.org/doi/10.1103/dd2d-kk3w}
}

@article{haldaneFractional1983,
  title = {Fractional Quantization of the {H}all Effect: A Hierarchy of Incompressible Quantum Fluid States},
  author = {Haldane, F. D. M.},
  journal = {Phys. Rev. Lett.},
  volume = {51},
  pages = {605--608},
  year = {1983},
  publisher = {American Physical Society},
  doi = {10.1103/PhysRevLett.51.605},
  url = {https://link.aps.org/doi/10.1103/PhysRevLett.51.605}
}

@article{trugmanExact1985,
  title = {Exact results for the fractional quantum {H}all effect with general interactions},
  author = {Trugman, S. A. and Kivelson, S.},
  journal = {Phys. Rev. B},
  volume = {31},
  pages = {5280},
  year = {1985},
  publisher = {American Physical Society},
  doi = {10.1103/PhysRevB.31.5280},
  url = {https://link.aps.org/doi/10.1103/PhysRevB.31.5280}
}

@article{mooreNonabelions1991,
  title = {Nonabelions in the fractional quantum {H}all effect},
  author = {Moore, Gregory and Read, Nicholas},
  journal = {Nuclear Physics B},
  volume = {360},
  pages = {362--396},
  year = {1991},
  doi = {10.1016/0550-3213(91)90407-O},
  url = {https://doi.org/10.1016/0550-3213(91)90407-O}
}

@article{liuTheory2025,
  title = {Theory of Generalized {L}andau Levels and Its Implications for Non-{A}belian States},
  author = {Liu, Zhao and Mera, Bruno and Fujimoto, Manato and Ozawa, Tomoki and Wang, Jie},
  journal = {Phys. Rev. X},
  volume = {15},
  issue = {3},
  pages = {031019},
  year = {2025},
  publisher = {American Physical Society},
  doi = {10.1103/1zg9-qbd6},
  url = {https://link.aps.org/doi/10.1103/1zg9-qbd6}
}

@article{dubrovinGround1980,
  title = {Ground states of a two-dimensional electron in a periodic magnetic field},
  author = {Dubrovin, B. A. and Novikov, S. P.},
  journal = {Sov. Phys. JETP},
  volume = {52},
  pages = {511},
  year = {1980},
  url = {https://ui.adsabs.harvard.edu/abs/1980JETP...52..511D}
}

@article{dongDirac2022,
  title = {Dirac electron under periodic magnetic field: Platform for fractional {C}hern insulator and generalized {W}igner crystal},
  author = {Dong, Junkai and Wang, Jie and Fu, Liang},
  journal = {arXiv e-prints},
  year = {2022},
  eprint = {2208.10516},
  archivePrefix = {arXiv},
  primaryClass = {cond-mat.mes-hall},
  doi = {10.48550/arXiv.2208.10516},
  url = {https://arxiv.org/abs/2208.10516}
}

@article{wuTopological2019,
  title = {Topological Insulators in Twisted Transition Metal Dichalcogenide Homobilayers},
  author = {Wu, Fengcheng and Lovorn, Timothy and Tutuc, Emanuel and Martin, Ivar and MacDonald, A. H.},
  journal = {Phys. Rev. Lett.},
  volume = {122},
  issue = {8},
  pages = {086402},
  year = {2019},
  publisher = {American Physical Society},
  doi = {10.1103/PhysRevLett.122.086402},
  url = {https://link.aps.org/doi/10.1103/PhysRevLett.122.086402}
}

@article{yuGiant2020,
  title = {Giant magnetic field from moir\'e induced {B}erry phase in homobilayer semiconductors},
  author = {Yu, Hongyi and Chen, Mingxing and Yao, Wang},
  journal = {National Science Review},
  volume = {7},
  number = {1},
  pages = {12--20},
  year = {2020},
  doi = {10.1093/nsr/nwz117},
  url = {https://doi.org/10.1093/nsr/nwz117}
}

@article{kolarRobustness2026,
  title = {Robustness of Real-Space Topology in Moir\'e Systems},
  author = {Kol{\'a}{\v{r}}, Kry{\v{s}}tof and Yang, Kang and von Oppen, Felix and Mora, Christophe},
  journal = {Phys. Rev. X},
  volume = {16},
  issue = {3},
  pages = {031043},
  year = {2026},
  publisher = {American Physical Society},
  doi = {10.1103/szqp-wp6h},
  url = {https://link.aps.org/doi/10.1103/szqp-wp6h}
}

@article{gannMonte1979,
  title = {Monte {C}arlo simulation of the classical two-dimensional one-component plasma},
  author = {Gann, R. C. and Chakravarty, Sudip and Chester, G. V.},
  journal = {Phys. Rev. B},
  volume = {20},
  issue = {1},
  pages = {326--344},
  year = {1979},
  publisher = {American Physical Society},
  doi = {10.1103/PhysRevB.20.326},
  url = {https://link.aps.org/doi/10.1103/PhysRevB.20.326}
}

@article{caillolA1982,
  title = {A {M}onte {C}arlo study of the classical two-dimensional one-component plasma},
  author = {Caillol, J. M. and Levesque, D. and Weis, J. J. and Hansen, J. P.},
  journal = {Journal of Statistical Physics},
  volume = {28},
  pages = {325},
  year = {1982},
  doi = {10.1007/BF01012609},
  url = {https://doi.org/10.1007/BF01012609}
}

@article{herlandFreezing2013,
  title = {Freezing of an unconventional two-dimensional plasma},
  author = {Herland, Egil V. and Babaev, Egor and Bonderson, Parsa and Gurarie, Victor and Nayak, Chetan and Radzihovsky, Leo and Sudb{\o}, Asle},
  journal = {Phys. Rev. B},
  volume = {87},
  issue = {7},
  pages = {075117},
  year = {2013},
  publisher = {American Physical Society},
  doi = {10.1103/PhysRevB.87.075117},
  url = {https://link.aps.org/doi/10.1103/PhysRevB.87.075117}
}

@article{berezinskiiDestruction1971,
  title = {Destruction of long-range order in one-dimensional and two-dimensional systems having a continuous symmetry group {I}. {C}lassical systems},
  author = {Berezinski{\u{\i}}, V. L.},
  journal = {Sov. Phys. JETP},
  volume = {32},
  pages = {493},
  year = {1971},
  url = {https://ui.adsabs.harvard.edu/abs/1971JETP...32..493B}
}

@article{berezinskiiDestruction1972,
  title = {Destruction of long-range order in one-dimensional and two-dimensional systems possessing a continuous symmetry group. {II}. {Q}uantum systems},
  author = {Berezinski{\u{\i}}, V. L.},
  journal = {Sov. Phys. JETP},
  volume = {34},
  pages = {610},
  year = {1972},
  url = {https://ui.adsabs.harvard.edu/abs/1972JETP...34..610B}
}

@article{kosterlitzOrdering1973,
  title = {Ordering, metastability and phase transitions in two-dimensional systems},
  author = {Kosterlitz, J. M. and Thouless, D. J.},
  journal = {J. Phys. C: Solid State Phys.},
  volume = {6},
  number = {7},
  pages = {1181--1203},
  year = {1973},
  doi = {10.1088/0022-3719/6/7/010},
  url = {https://doi.org/10.1088/0022-3719/6/7/010}
}

@article{kosterlitzThe1974,
  title = {The critical properties of the two-dimensional {xy} model},
  author = {Kosterlitz, J. M.},
  journal = {J. Phys. C: Solid State Phys.},
  volume = {7},
  number = {6},
  pages = {1046--1060},
  year = {1974},
  doi = {10.1088/0022-3719/7/6/005},
  url = {https://doi.org/10.1088/0022-3719/7/6/005}
}

@article{minnhagenThe1987,
  title = {The two-dimensional {C}oulomb gas, vortex unbinding, and superfluid-superconducting films},
  author = {Minnhagen, Petter},
  journal = {Rev. Mod. Phys.},
  volume = {59},
  pages = {1001},
  year = {1987},
  publisher = {American Physical Society},
  doi = {10.1103/RevModPhys.59.1001},
  url = {https://link.aps.org/doi/10.1103/RevModPhys.59.1001}
}

@article{deutschEquilibrium1974,
  title = {Equilibrium properties of a two-dimensional {C}oulomb gas},
  author = {Deutsch, C. and Lavaud, M.},
  journal = {Phys. Rev. A},
  volume = {9},
  issue = {6},
  pages = {2598--2616},
  year = {1974},
  publisher = {American Physical Society},
  doi = {10.1103/PhysRevA.9.2598},
  url = {https://link.aps.org/doi/10.1103/PhysRevA.9.2598}
}

@article{hansenTwo1985,
  title = {Two-body correlations and pair formation in the two-dimensional {C}oulomb gas},
  author = {Hansen, J. P. and Viot, P.},
  journal = {Journal of Statistical Physics},
  volume = {38},
  pages = {823--850},
  year = {1985},
  doi = {10.1007/BF01010417},
  url = {https://doi.org/10.1007/BF01010417}
}

@article{samajThermodynamic2000,
  title = {Thermodynamic properties of the two-dimensional two-component plasma},
  author = {{\v{S}}amaj, L. and Trav{\v{e}}nec, I.},
  journal = {Journal of Statistical Physics},
  volume = {101},
  pages = {713},
  year = {2000},
  eprint = {cond-mat/0004021},
  archivePrefix = {arXiv},
  url = {https://arxiv.org/abs/cond-mat/0004021}
}

@article{kalinayThermodynamic2002,
  title = {Thermodynamic properties of the two-dimensional {C}oulomb gas in the low-density limit},
  author = {Kalinay, P. and {\v{S}}amaj, L.},
  journal = {Journal of Statistical Physics},
  volume = {106},
  pages = {857--874},
  year = {2002},
  doi = {10.1023/A:1014088716338},
  url = {https://doi.org/10.1023/A:1014088716338}
}

@article{tobochnikMonte1979,
  title = {Monte {C}arlo study of the planar spin model},
  author = {Tobochnik, Jan and Chester, G. V.},
  journal = {Phys. Rev. B},
  volume = {20},
  issue = {9},
  pages = {3761--3769},
  year = {1979},
  publisher = {American Physical Society},
  doi = {10.1103/PhysRevB.20.3761},
  url = {https://link.aps.org/doi/10.1103/PhysRevB.20.3761}
}

@article{vanhimbergenHelicity1981,
  title = {Helicity modulus and specific heat of classical {XY} model in two dimensions},
  author = {Van Himbergen, J. E. and Chakravarty, Sudip},
  journal = {Phys. Rev. B},
  volume = {23},
  issue = {1},
  pages = {359--361},
  year = {1981},
  publisher = {American Physical Society},
  doi = {10.1103/PhysRevB.23.359},
  url = {https://link.aps.org/doi/10.1103/PhysRevB.23.359}
}

@article{guptaCritical1992,
  title = {Critical behavior of the two-dimensional {XY} model},
  author = {Gupta, Rajan and Baillie, Clive F.},
  journal = {Phys. Rev. B},
  volume = {45},
  issue = {6},
  pages = {2883--2898},
  year = {1992},
  publisher = {American Physical Society},
  doi = {10.1103/PhysRevB.45.2883},
  url = {https://link.aps.org/doi/10.1103/PhysRevB.45.2883}
}

@article{liKosterlitzThouless2020,
  author  = {Li, Han and Liao, Yuan Da and Chen, Bin-Bin and Zeng, Xu-Tao and Sheng, Xian-Lei and Qi, Yang and Meng, Zi Yang and Li, Wei},
  title   = {{Kosterlitz--Thouless} melting of magnetic order in the triangular quantum {Ising} material {TmMgGaO$_4$}},
  journal = {Nature Communications},
  volume  = {11},
  pages   = {1111},
  year    = {2020},
  doi     = {10.1038/s41467-020-14907-8},
  url     = {https://doi.org/10.1038/s41467-020-14907-8}
}

@article{huEvidence2020,
  author  = {Hu, Ze and Ma, Zhen and Liao, Yuan-Da and Li, Han and Ma, Chunsheng and Cui, Yi and Shangguan, Yanyan and Huang, Zhentao and Qi, Yang and Li, Wei and Meng, Zi Yang and Wen, Jinsheng and Yu, Weiqiang},
  title   = {Evidence of the {Berezinskii--Kosterlitz--Thouless} phase in a frustrated magnet},
  journal = {Nature Communications},
  volume  = {11},
  pages   = {5631},
  year    = {2020},
  doi     = {10.1038/s41467-020-19380-x},
  url     = {https://doi.org/10.1038/s41467-020-19380-x}
}

@ARTICLE{canoIdeal2026,
       author = {{Cano}, Jennifer and {Wang}, Jie},
        title = "{Ideal Quantum Geometry for Fractional Chern Insulators}",
      journal = {arXiv e-prints},
         year = 2026,
        month = jun,
          eid = {arXiv:2606.05496},
        pages = {arXiv:2606.05496},
          doi = {10.48550/arXiv.2606.05496},
archivePrefix = {arXiv},
       eprint = {2606.05496},
 primaryClass = {cond-mat.str-el},
       adsurl = {https://scixplorer.org/abs/2026arXiv260605496C}
}

@article{girvinMagneto-roton1986,
  title = {Magneto-roton theory of collective excitations in the fractional quantum Hall effect},
  author = {Girvin, S. M. and MacDonald, A. H. and Platzman, P. M.},
  journal = {Phys. Rev. B},
  volume = {33},
  issue = {4},
  pages = {2481--2494},
  numpages = {0},
  year = {1986},
  month = {Feb},
  publisher = {American Physical Society},
  doi = {10.1103/PhysRevB.33.2481},
  url = {https://link.aps.org/doi/10.1103/PhysRevB.33.2481}
}

@ARTICLE{luebbekePlasma2026,
       author = {{L{\"u}bbeke}, Tom-Lukas and {Devakul}, Trithep},
        title = "{Plasma phase diagram of Laughlin states in moir{\'e} ideal Chern bands}",
      journal = {arXiv e-prints},
         year = 2026,
        month = dec,
          eid = {arXiv:2612.14172},
        pages = {arXiv:2612.14172},
          doi = {10.48550/arXiv.2612.14172},
archivePrefix = {arXiv},
       eprint = {2612.14172},
 primaryClass = {cond-mat.mes-hall},
       adsurl = {https://scixplorer.org/abs/2026arXiv261214172L}
}

@article{LevinLiFisher1994,
  author = {Levin, Yan and Li, Xiao-jun and Fisher, Michael E.},
  title = {Coulombic Criticality in General Dimensions},
  journal = {Phys. Rev. Lett.},
  volume = {73},
  pages = {2716--2719},
  year = {1994},
  doi = {10.1103/PhysRevLett.73.2716}
}

@article{FisherLiLevin1995,
  author = {Fisher, Michael E. and Li, Xiao-jun and Levin, Yan},
  title = {On the Absence of Intermediate Phases in the Two-Dimensional Coulomb Gas},
  journal = {J. Stat. Phys.},
  volume = {79},
  pages = {1--11},
  year = {1995},
  doi = {10.1007/BF02179380}
}

\clearpage
\onecolumngrid

\setcounter{section}{0}
\setcounter{equation}{0}
\setcounter{figure}{0}
\setcounter{secnumdepth}{3}
\renewcommand{\thesection}{\Roman{section}}
\renewcommand{\theequation}{S\arabic{equation}}
\renewcommand{\thefigure}{S\arabic{figure}}
\def\theHsection{supplement.\arabic{section}}
\def\theHequation{supplement.\arabic{equation}}
\def\theHfigure{supplement.\arabic{figure}}

\begin{center}
  {\Large\bfseries Supplemental Material\par}
\end{center}

\section{Hybrid Monte Carlo algorithm}\label{sec:SM_HMC}
The sampling of the wave function in this study is done using the Hybrid Monte Carlo algorithm~\cite{wang2026hybrid,wangMany2026}. In the plasma analogy~\cite{morfMonte1986,ciftjaMonte2003}, $|\Psi(\{z_i\})|^2=e^{-V(\{z_i\})}$, with
\begin{equation}
\begin{aligned}
V(\{z_i\})={}&-2\sum_{v=1}^{m}\ln|f(Z-Z_v)|\\
&-2m\sum_{i<j}^{N_e}\ln|f(z_i-z_j)|
+2\sum_{i=1}^{N_e}\phi(\mathbf r_i).
\end{aligned}
\end{equation}

We evaluate the theta functions that enter onto $f$ above, using the first four terms of its series with nome $\mathfrak q=e^{-\pi}$.

Introducing independent Gaussian momenta $\mathbf{p}_i$ gives an auxiliary Hamiltonian and fictitious equations of motion,
\begin{equation}
\begin{aligned}
\mathcal H&=V+\frac12\sum_i \mathbf{p}_i^2,\\
\dot{\mathbf{r}}_i&=\frac{\partial\mathcal H}{\partial \mathbf{p}_i}
=\mathbf p_i,\qquad
\dot{\mathbf{p}}_i=-\frac{\partial\mathcal H}{\partial \mathbf{r}_i}
=-\nabla_iV.
\end{aligned}
\label{eq:H_dynamics}
\end{equation}

Here, the dot denotes differentiation with respect to fictitious time. Hamiltonian-guided trajectories propose collective updates of all electron coordinates, reducing the random-walk behavior associated with local Metropolis updates. 

Each trajectory starts with freshly sampled momenta $\mathbf{p}_i$ and position $\mathbf{r}_i$. The leapfrog algorithm, a reversible, volume-preserving integrator, generates the proposal according to Eq. (\ref{eq:H_dynamics}), which is accepted with probability $\min(1,e^{-\Delta\mathcal H})$.

\section{Reconstruction of the cumulative screening response}\label{sec:SM_screening}

We reconstruct the cumulative screening response $Q(r)$ from the discrete
momentum-space dielectric data. Introducing dimensionless momenta
$\mathbf k=\ell_B\mathbf q$ and distances $r=R/\ell_B$, we define
\begin{equation}
E(\mathbf k)=\epsilon^{-1}(\mathbf q),\qquad
F(\mathbf k)=1-E(\mathbf q)
=\frac{2mS(\mathbf q)}{k^2}.
\end{equation}
The reconstruction preserves the measured directional dependence and
completes the unmeasured momentum ranges using the long-wavelength
behavior of the assigned phase and the analytically determined
large-momentum asymptote.

\paragraph{Large-momentum asymptote.}
The leading large-$q$ response follows from particle self-correlations.
For $N$ continuously moving particles on a torus of area $A$, define
\begin{equation}
\rho_{\mathbf q}=\sum_{j=1}^{N}e^{-i\mathbf q\cdot\mathbf r_j},
\qquad
\delta\rho_{\mathbf q}=\rho_{\mathbf q}-\langle\rho_{\mathbf q}\rangle,
\qquad
C(\mathbf q)=\frac{\langle|\delta\rho_{\mathbf q}|^2\rangle}{A}.
\end{equation}
Separating the self and distinct-particle contributions gives
\begin{equation}
AC(\mathbf q)
=N+\sum_{i\ne j}
\left\langle e^{-i\mathbf q\cdot(\mathbf r_i-\mathbf r_j)}\right\rangle
-|\langle\rho_{\mathbf q}\rangle|^2.
\end{equation}
At fixed solenoid radius $\sigma>0$, the one- and two-particle
probability densities are integrable on the finite torus. Their
oscillatory Fourier components therefore vanish as $|\mathbf q|\to\infty$,
whereas each self-correlation contributes exactly one. Consequently,
$C(\mathbf q)=\bar n+o(1)$, where $\bar n=N/A$, without assuming
rotational symmetry.

For the logarithmic interaction $v(r)=-g\ln(r/r_0)$, the Fourier
component is $v(q)=2\pi g/q^2$. Classical linear response to an external
potential-energy mode gives
$\delta n(\mathbf q)=-\beta_T C(\mathbf q)U_{\mathrm{ext}}(\mathbf q)$,
where $\beta_T$ is the inverse temperature. The corresponding diagonal,
cell-averaged inverse dielectric response is
\begin{equation}
\epsilon^{-1}(\mathbf q)
=\frac{U_{\mathrm{ext}}(\mathbf q)+v(q)\delta n(\mathbf q)}
       {U_{\mathrm{ext}}(\mathbf q)}
=1-\frac{2\pi\Gamma}{q^2}C(\mathbf q),
\qquad \Gamma=\beta_T g.
\end{equation}
Using $\Gamma=2m$ and $\bar n=(2\pi m\ell_B^2)^{-1}$, we obtain
\begin{equation}
E(\mathbf k)=1-\frac{2}{k^2}+o(k^{-2}),
\qquad
F(\mathbf k)=\frac{2}{k^2}+o(k^{-2}).
\label{eq:screening_high_k}
\end{equation}
With our normalization
$S(\mathbf q)=\langle|\delta\rho_{\mathbf q}|^2\rangle/(mN)$,
this is equivalent to $S(\mathbf q)\to1/m$.
The leading tail is isotropic and common to both phases: it resolves
individual particles, whereas the distinction between screening and
dielectric behavior concerns the opposite limit, $q\to0$.
The large-$q$ limit is taken at fixed $\sigma>0$; it does not assume
interchangeability with the singular limit $\sigma\to0$.

\paragraph{Long-wavelength completion and interpolation.}
The measured momenta lie on a square grid
$|k_x|,|k_y|\le K$ with spacing $\Delta$, excluding the origin, where $\Delta=\sqrt{\frac{2\pi}{mN_e}}$ in our simulation. To complete the missing small-momentum region, we use
\begin{equation}
E_{\mathrm{IR}}(k)=
\begin{cases}
a+bk^2, & \text{dielectric},\\[3pt]
\dfrac{ak^2}{1+bk^2},\quad b\ge0, & \text{plasma}.
\end{cases}
\end{equation}
The coefficients are fitted by equally weighted least squares to the
means of the first four nonzero momentum shells,
$k^2/\Delta^2=1,2,4,5$. Phase assignments are determined independently.
The dielectric fit estimates a finite intercept, while the plasma
completion imposes $E_{\mathrm{IR}}(0)=0$ and allows curvature over the
fitted range. Its numerator coefficient $a$ is unrestricted in sign.

Within the measured square, we use range-preserving $C^1$ bicubic
Hermite interpolation, including the central value
$I(0,0)=1-E_{\mathrm{IR}}(0)$. The interpolant reproduces every measured
node, retains angular dependence, and limits its slopes so that each
cell remains within the range of its corner values. This prevents
interpolation overshoot beyond the local data range without replacing
the two-dimensional data by shell averages. The IR model is used for
$k\le\Delta/2$ and joined smoothly to the interpolant over
$\Delta/2<k<\Delta$ using a quintic blend with vanishing first and second
derivatives at its endpoints. All measured nonzero-momentum values remain unchanged.

\begin{figure}[htp!]
    \centering
    \includegraphics[width=\textwidth]{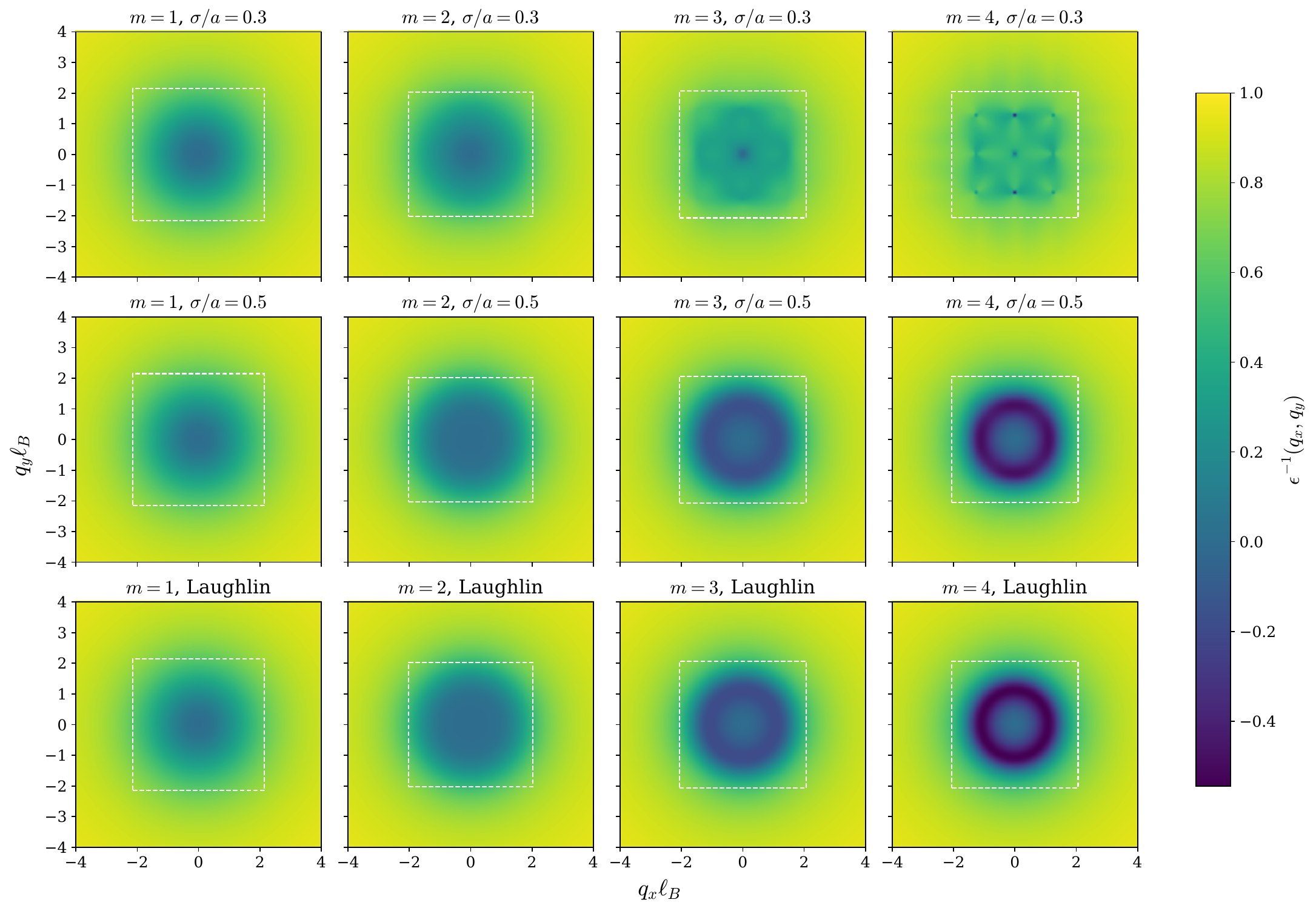}
    \caption{Two-dimensional reconstruction of the inverse dielectric response. Colors show \(E(\mathbf{k})=\epsilon^{-1}(\mathbf{q})\) on a common scale, with dimensionless momentum components \(k_x=q_x\ell_B\) and \(k_y=q_y\ell_B\), where \(\ell_B\) is the magnetic length. From left to right, the columns correspond to \(m=1,2,3,4\) at filling \(\nu=1/m\). From top to bottom, the rows show solenoid radii \(\sigma/a=0.30\) and \(0.50\), followed by the uniform-field Laughlin reference, where \(a\) is the solenoid lattice spacing. The white dashed squares delimit the sampled momentum grids. Within each square, the reconstruction interpolates the sampled values and uses a phase-dependent fit near \(\mathbf{k}=0\). Outside the square, it matches smoothly to the isotropic large-momentum asymptote \(E(\mathbf{k})=1-2/k^2+o(k^{-2})\), with \(k=|\mathbf{k}|\). The \(\sigma/a=0.50\) maps closely resemble the uniform-field references, while directional variations are visible at \(\sigma/a=0.30\), especially for \(m=4\).}
    \label{fig:2Deps}
\end{figure}

\paragraph{Continuation beyond the measured momenta.}
Equation~\eqref{eq:screening_high_k} motivates the auxiliary baseline
\begin{equation}
P_\beta(k)=\frac{2[1-e^{-k^2/\beta}]}{k^2},
\qquad P_\beta(0)=\frac{2}{\beta}.
\end{equation}
This function has the required $2/k^2$ tail and is regular at the origin.
For finite-$\sigma$ states, its crossover parameter $\beta\ge0.5$ is
fitted by least squares to the outermost grid perimeter. The asymptotic
derivation fixes the leading tail; the Gaussian crossover in $P_\beta$
is a reconstruction choice, and $\beta$ is an auxiliary matching
parameter rather than a physical source width.

Outside the square of measured momenta, we continue the residual $I-P_\beta$ smoothly toward
zero while matching its boundary value and first derivative. Along
each outward coordinate direction, the continuation takes the form
\begin{equation}
R(s)=
\left[R_0+s\left(R'_0+\frac{R_0}{\lambda}\right)\right]e^{-s/\lambda},
\qquad s\ge0,
\end{equation}
where $R_0$ and $R'_0$ are the boundary residual and its outward
derivative. Applying this rule in both coordinates also defines the
exterior corner regions. We use $\lambda=0.5$ in dimensionless momentum
units and set external extrapolation $F_{\mathrm{ext}}=P_\beta+R$.
The continuation carries the measured anisotropy beyond the boundary
and gradually approaches the isotropic leading tail. Its exponential
relaxation is a smooth matching prescription; the asymptotic argument
does not determine the subleading decay.

For uniform Laughlin references, we fix $\beta=2$. Where the boundary
residual $H=I-P_2$ is strictly positive, we continue
$L=\ln H+k^2/2$ by the same matched rule and use
\begin{equation}
F_{\mathrm{ext}}(\mathbf k)
=P_2(k)+\exp[-k^2/2+L_{\mathrm{ext}}(\mathbf k)].
\end{equation}
This prescription preserves the exterior bound $F_{\mathrm{ext}}\ge P_2$.
If a nonpositive boundary residual is encountered, we instead continue
$I-P_2$ additively throughout the entire exterior of that reference
and recompute the integral. This fallback preserves the boundary values,
first derivatives, and leading $2/k^2$ tail, while allowing either sign
of $F_{\mathrm{ext}}-P_2$ and therefore relaxing the exterior lower-bound constraint. As an illustration, the inverse dielectric constant $E(\mathbf{k})$ after interpolation for small-$q$ and large-$q$ continuation is shown in Fig. (\ref{fig:2Deps}).

\paragraph{Transformation to real space.}
After completing the two-dimensional reconstruction, we form its angular
average,
\begin{equation}
\overline F_{\mathrm{rec}}(k)
=\frac{1}{2\pi}\int_0^{2\pi}
F_{\mathrm{rec}}(k\cos\theta,k\sin\theta)\,d\theta.
\end{equation}
where $F_{rec}$ is the combination of measured momenta and extrapolation. The cumulative response within a disk is then
\begin{equation}
Q(r)=r\int_0^\infty
\overline F_{\mathrm{rec}}(k)J_1(kr)\,dk.
\end{equation}

This expression follows exactly by integrating the two-dimensional inverse Fourier transform over the disk. Angular averaging at this stage therefore requires no assumption of an isotropic response. Our sign convention makes $Q$ minus the induced charge enclosed by
the disk, normalized by the positive test charge.

\begin{figure} [htp!]
    \centering
    \includegraphics[width=\textwidth]{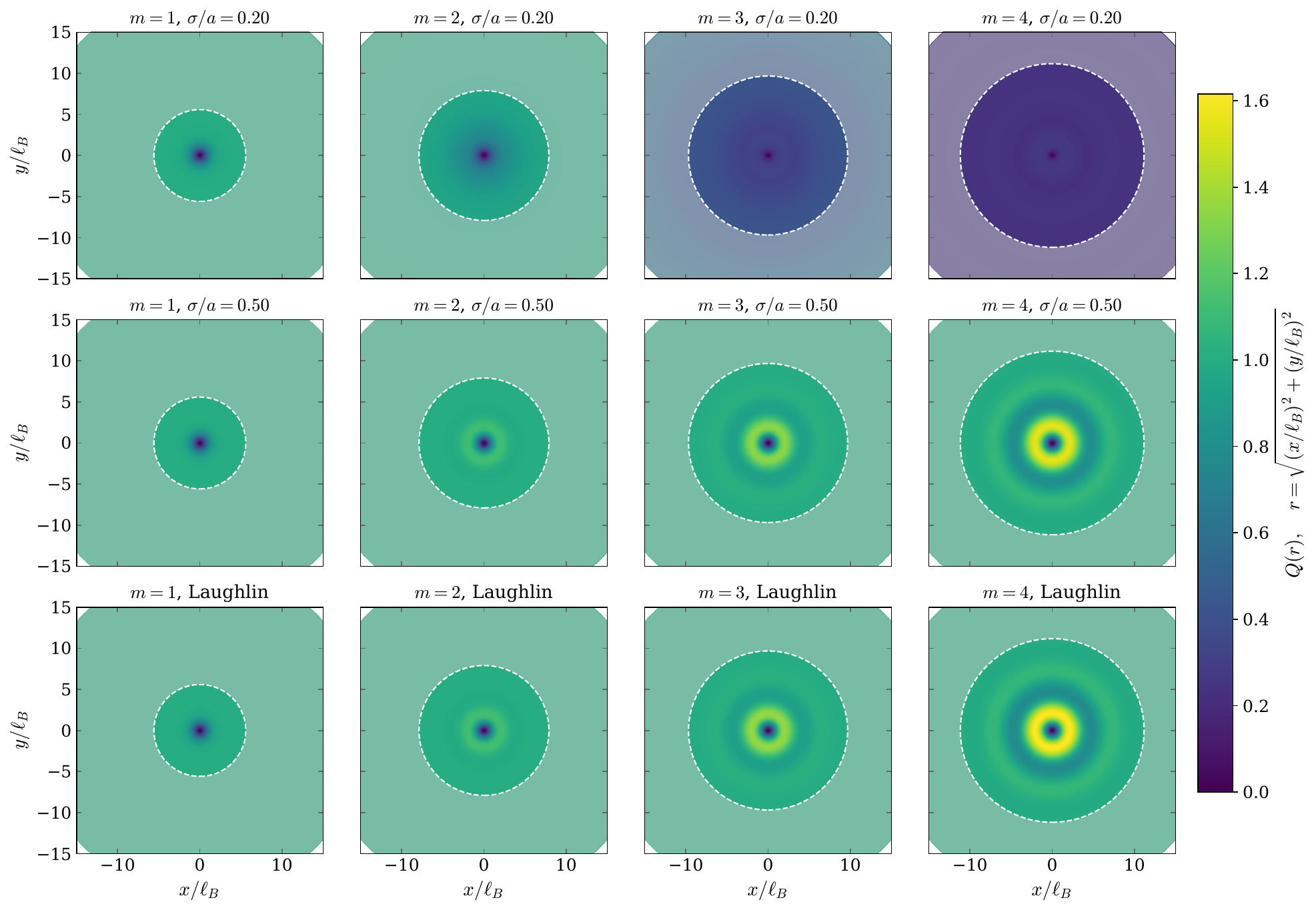}
    \caption{Real-space maps of the cumulative screening charge. Each point is colored by \(Q(r)\) for a disk centered on the test charge, with dimensionless radius \(r=\sqrt{(x/\ell_B)^2+(y/\ell_B)^2}\). Here \(Q(r)\) is minus the induced charge enclosed by the disk, normalized by the positive test charge, so \(Q=1\) denotes complete screening. The columns show \(m=1,2,3,4\) from left to right. The rows show \(\sigma/a=0.20\), \(\sigma/a=0.50\), and the uniform-field Laughlin reference from top to bottom. The white dashed circles and lighter exterior shading mark radii beyond the finite-size resolution scale \(r=L/(2\pi\ell_B)\), where \(L\) is the torus side length and the reconstruction becomes more sensitive to the small-momentum extrapolation. For \(\sigma/a=0.50\) and the uniform-field references, the bright rings at \(m=3,4\) indicate oscillations at intermediate radii before \(Q(r)\) approaches unity. At \(\sigma/a=0.20\), the accumulated charge for \(m=3,4\) remains substantially below unity over the displayed range. For $m=3$, $Q(r)$ has a tendency to increase slowly as $r \rightarrow \infty$, indicating a bad plasma phase, while it stays at a plateau for $m=4$.}
    \label{fig:Qr}
\end{figure}

To retain the full large-momentum tail, we transform $P_\beta$
analytically and integrate only the remaining, rapidly decaying part:
\begin{equation}
Q(r)=\frac{2}{\beta}\left[1-e^{-z}+zE_1(z)\right]
+r\int_0^\infty
\left[\overline F_{\mathrm{rec}}(k)-P_\beta(k)\right]J_1(kr)\,dk,
\qquad z=\frac{\beta r^2}{4},
\end{equation}
where $E_1(z)=\int_z^\infty e^{-t}\,dt/t$, with $zE_1(z)\to0$
at the origin. Thus $Q(0)=0$. The angular average uses 512 uniformly
spaced midpoint angles, and the remainder is evaluated by Simpson
quadrature on 8,001 radial momentum points up to
$k_{\mathrm{num}}=\sqrt{2}(K+30\lambda)$.
The analytic contribution includes the infinite $2/k^2$ tail.
No additional Fourier damping factor is applied.

The reconstructed total screening is fixed by the long-wavelength
completion:
\begin{equation}
Q(\infty)=1-E_{\mathrm{IR}}(0)=
\begin{cases}
1-a, & \text{dielectric},\\
1, & \text{plasma}.
\end{cases}
\end{equation}

As a reference, the reconstructed cumulative screening charge $Q(r)$ is shown in Fig. (\ref{fig:Qr}). The dashed line marks the real-space resolution limit: the response inside this boundary is resolved by the measured momentum-space data, whereas the response outside relies on long-wavelength extrapolation. In the dielectric phase, $Q(r)$ approaches a finite plateau $Q(\infty)<1$, indicating incomplete screening. By contrast, in the plasma phase, $Q(r)$ rapidly converges to unity, consistent with perfect screening. Bad plasma is an intermediate phase, where $Q(r)$ continues to converge to unity slowly.

\end{document}